\documentclass[aps,prl,reprint,superscriptaddress,floatfix,nofootinbib]{revtex4-2}
\usepackage{graphicx}
\graphicspath{{figs/}}
\usepackage{amsmath,amssymb}
\usepackage{bm}
\usepackage[colorlinks=true,allcolors=blue]{hyperref}

\newcommand{\Utw}{U_{\mathrm{tw}}}
\newcommand{\gt}{\widetilde\gamma_3}

\allowdisplaybreaks[2]
\begin{document}

\title{Direct interferometric measurement of a quantized rank-3 many-body twist invariant across a magnetization-plateau transition}

\author{Deren~Liu}
\affiliation{Nanyang Technological University, Singapore}

\date{\today}

\begin{abstract}
The Hida--Affleck ring is a frustrated spin-$\tfrac12$ Heisenberg chain between the $J_1$--$J_2$ chain and a sum of four-spin projectors.  Its one-third magnetization plateau holds two gapped phases with the same magnetization, period, and quantum numbers.  In both phases the low-energy space is a three-state multiplet.  The twist phase of an arbitrary single state does not distinguish them, because the choice of one state in the multiplet is a choice of basis.  We use instead the rank-3 twist invariant, the phase of the determinant of the twist operator projected onto the multiplet.  Among the invariants of this form built from translation eigenstates, an exact translation identity makes the three-state determinant the first that does not vanish.  We find that lattice inversion pins it to one of two values that differ by $\pi$ and reduces it to the twist phase of one eigenstate of the multiplet.  We measure the invariant on IBM superconducting processors at $L=6$, $12$, and $18$ with an interferometer in which an ancilla qubit controls the twist and not the state preparation.  At $L=6$ all nine complex entries of the projected twist are read by interference along the interpolation between the two phases, and the entry that connects the two degenerate states of the multiplet falls to the level set by the finite number of shots at the finite-size transition.  At $L=12$ and $18$ one uncontrolled state-preparation circuit prepares that eigenstate, and one overlap per coupling gives the invariant.  The quantized jump of the invariant across the plateau transition is resolved at each size.
\end{abstract}

\maketitle

\section{Introduction}

Programmable quantum processors can now prepare correlated many-body states on tens to hundreds of qubits and measure observables that are otherwise hard to access, from topologically ordered states and their nonlocal order parameters~\cite{satzinger2021} to the dynamics of spin models on more than a hundred qubits~\cite{kim2023}.  Natural targets for such processors are the quantized invariants that characterize gapped phases, quantities that are not expectation values of local order parameters.  On current hardware nonlocal order parameters and quantized invariants have been measured for systems with a unique ground state~\cite{smith2022,xiao2023,kumaran2024,pennington2026,herrmann2022,sun2023,will2025}, and the matrix-valued geometry of degenerate levels has been measured on small superconducting circuits~\cite{abdumalikov2013,zheng2022}.  Here we measure such an invariant for a plateau whose low-energy space is a three-state multiplet.  The invariant takes in the whole multiplet at a single point of the Hamiltonian.  It needs no loop of Hamiltonians to transport the states around, which a Berry phase along a path~\cite{tan2025} or a Wilson loop of a multiplet~\cite{wilczek1984,mm2018} requires.

We study the spin-$\tfrac12$ Heisenberg ring
\begin{align}
H(\theta)=\frac{1}{24}\sum_{i=0}^{L-1}\Big[&30\,{\bm S}_i\!\cdot\!{\bm S}_{i+1}
 +20\,{\bm S}_i\!\cdot\!{\bm S}_{i+2}
 +10\,\theta\,{\bm S}_i\!\cdot\!{\bm S}_{i+3}\nonumber\\
 &+8\theta\,({\bm S}_i\!\cdot\!{\bm S}_{i+1})({\bm S}_{i+2}\!\cdot\!{\bm S}_{i+3})\nonumber\\
 &+8\theta\,({\bm S}_i\!\cdot\!{\bm S}_{i+2})({\bm S}_{i+1}\!\cdot\!{\bm S}_{i+3})\nonumber\\
 &+8\theta\,({\bm S}_i\!\cdot\!{\bm S}_{i+3})({\bm S}_{i+1}\!\cdot\!{\bm S}_{i+2})\Big],
\label{eq:ha}
\end{align}
with $L$ sites, site indices modulo $L$ (periodic boundary conditions), spin-$\tfrac12$ operators $\bm S_i$, and interpolation parameter $\theta$ [Supplemental Material (SM), Sec.~S1].
Hida and Affleck introduced this one-parameter family to study a
magnetization-plateau transition~\cite{hida2005}.  At $\theta=0$ it is $1.25$
times the frustrated $J_1$--$J_2$ chain at $J_2/J_1=2/3$, which has a
magnetization plateau at one third of saturation~\cite{okunishi2003}: over a range of magnetic field the total magnetization $S^z_{\rm tot}=\sum_iS^z_i$ stays fixed at $L/6$ and the spectrum above the ground space is gapped.  At $\theta=1$ the Hamiltonian is, up to an additive constant, a sum of projectors onto total spin two of each group of four consecutive sites.  Its exact ground states at the magnetization of the plateau are the three translations of the product state $00u$, a nearest-neighbor singlet followed by a polarized spin repeated around the ring (SM, Sec.~S1).  Each term of Eq.~\eqref{eq:ha} conserves $S^z_{\rm tot}$, so throughout this work we diagonalize $H(\theta)$ in the sector $S^z_{\rm tot}=L/6$.  A magnetic field anywhere inside the plateau selects this block as the ground sector and contributes a constant within it.  Throughout, $L$ is a multiple of three.

\begin{figure}[t]
\centering
\includegraphics[width=\columnwidth]{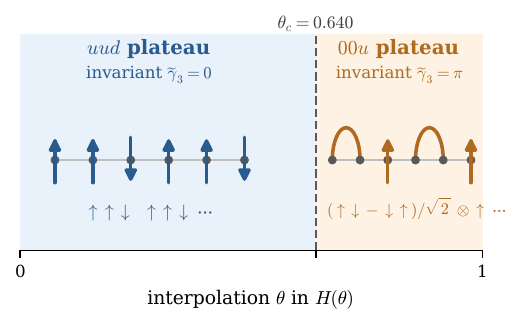}
\caption{\textbf{The two plateau phases of $H(\theta)$.}  Left: the $uud$ plateau, the classical plateau of Ref.~\cite{hida2005}, site-centered, adiabatically connected to the translations of the period-three product state.  Right: the $00u$ plateau, their quantum plateau, bond-centered, a nearest-neighbor singlet (arc) followed by a polarized spin, exact at $\theta=1$.  The normalized invariant, Eq.~\eqref{eq:normalized}, is $0$ on the left and $\pi$ on the right.  The transition in the thermodynamic limit is at $\theta_c=0.640(1)$ (SM, Sec.~S1).}
\label{fig:phases}
\end{figure}

The plateau contains two gapped phases.  For small $\theta$ the phase is the $uud$ plateau, the classical plateau of Hida and Affleck~\cite{hida2005}, where $u$ and $d$ denote spin up and spin down.  Its multiplet is adiabatically connected to the span of the three translations of the product state $|uud\,uud\cdots\rangle$.  For $\theta$ near one the phase is the $00u$ plateau described above, their quantum plateau (Fig.~\ref{fig:phases}).  In both phases
lattice translation is spontaneously broken to period three.  This is the
pattern that the Oshikawa--Yamanaka--Affleck condition requires~\cite{oya1997}.
A magnetization plateau of a spin-$S$ chain at magnetization $m$ per site requires $n(S-m)$ to be an integer, where $n$ is the number of sites in the ground-state unit cell.  At $S=\tfrac12$ and $m=\tfrac16$ the period must therefore be a multiple of three.  The low-energy space of a period-three plateau is a three-state multiplet separated by a gap from the fourth state (SM, Sec.~S1).  The multiplet is exactly degenerate at $\theta=1$, and its splitting closes as $1/L$ near the transition and faster away from it.  The two phases therefore share the conventional quantum numbers: the magnetization, the period $n=3$, and the integer $n(S-m)=1$.  A continuous transition separates them~\cite{hida2005}.

The two phases break the same symmetry to the same residual group and share the conventional plateau quantum numbers.  Their symmetry-broken states differ in the magnetization profile~\cite{hida2005}, but on a finite ring every momentum eigenstate of the multiplet has a uniform profile.  The twist determinant of the three-state multiplet gives one inversion-pinned number, quantized on every ring, with no symmetry breaking and no extrapolation.  We define this rank-3 twist invariant and measure it on IBM quantum processors.  At $L=6$ we interfere all nine entries of the projected twist matrix.  At $L=12$ and $18$ we measure the twist phase of one inversion eigenstate of the multiplet, one overlap per coupling.

\section{The twist invariant of the plateau multiplet}

\subsection{Definition and basis independence}

For a gapped phase with a unique ground state, the twist operator of Lieb, Schultz, and Mattis~\cite{lsm1961},
\begin{equation}
 \Utw=\exp\!\left[i\frac{2\pi}{L}\sum_{j=0}^{L-1}jS_j^z\right]
 \label{eq:twist}
\end{equation}
is the spin analogue of the operator whose ground-state expectation value Resta identified with the polarization of a periodic system~\cite{resta1998}, and its expectation value was used by Nakamura and Todo as an order parameter for valence-bond-solid states~\cite{nakamuratodo2002,nakamura2002}.  It is a nonlocal polarization marker that needs no adiabatic loop.  In this
plateau the low-energy space is a multiplet of $N$ states.  We project the
twist onto it,
\begin{equation}
 Z_{ab}=\langle p_a|\Utw|p_b\rangle,
 \qquad \gamma_N=-\arg\det Z ,
 \label{eq:det}
\end{equation}
with $|p_a\rangle$, $a=0,\dots,N-1$, an orthonormal basis of the multiplet, and $\gamma_N$ defined where $\det Z\neq0$.
A different basis of the same multiplet, related to the first by a unitary $N\times N$ matrix $V$, gives a different matrix and the same determinant.  The new bra and ket are
\begin{equation}
 \langle p'_a|=\sum_{c}V^{*}_{ca}\langle p_c|,\qquad
 |p'_b\rangle=\sum_{d}V_{db}|p_d\rangle,
 \label{eq:basis}
\end{equation}
and the new matrix element is
\begin{align}
 Z'_{ab}&=\langle p'_a|\Utw|p'_b\rangle
 \label{eq:basisZ1}\\
 &=\Big(\sum_{c}V^{*}_{ca}\langle p_c|\Big)\Utw\Big(\sum_{d}V_{db}|p_d\rangle\Big)
 \label{eq:basisZ2}\\
 &=\sum_{c}\sum_{d}V^{*}_{ca}\,\langle p_c|\Utw|p_d\rangle\,V_{db}
 \label{eq:basisZ3}\\
 &=\sum_{c,d}(V^{\dagger})_{ac}\,Z_{cd}\,V_{db}=(V^{\dagger}ZV)_{ab}.
 \label{eq:basisZ}
\end{align}
Equation~\eqref{eq:basisZ2} inserts Eq.~\eqref{eq:basis}.  Equation~\eqref{eq:basisZ3} uses the linearity of $\Utw$, which moves the two sums and their coefficients in front of the matrix element.  Equation~\eqref{eq:basisZ} uses the definition $Z_{cd}=\langle p_c|\Utw|p_d\rangle$ of Eq.~\eqref{eq:det} and the adjoint $V^{*}_{ca}=(V^{\dagger})_{ac}$, after which the double sum is the $(a,b)$ entry of the matrix product $V^{\dagger}ZV$.  The determinant of a product is the product of
the determinants, so
\begin{equation}
 \det Z'=\det V^{\dagger}\,\det Z\,\det V=|\det V|^{2}\det Z=\det Z,
 \label{eq:basisdet}
\end{equation}
because $\det V^{\dagger}=(\det V)^{*}$ and $|\det V|=1$ for a unitary
matrix.  Equation~\eqref{eq:det} is therefore a property of the multiplet
and not of the basis.  Loop determinants, the Wilson loops of a
quasi-degenerate multiplet along a closed path of twist angles, are known
geometric invariants~\cite{wilczek1984,mm2018}.  Equation~\eqref{eq:det} is
their single-point counterpart, one operator at one point in place of a product of overlaps along the path, and the inversion symmetry treated below is what makes the single point sufficient.  We call $\det Z$ the multiplet twist determinant and $\gamma_N$ of Eq.~\eqref{eq:det} the rank-$N$ twist invariant.  Both the rank $N$ that gives a nonzero determinant and the quantization of its phase follow from the symmetries of Eq.~\eqref{eq:ha}: the $U(1)$ rotation generated by
$S^z_{\rm tot}$ fixes the sector, lattice translation $T$ supplies a
selection rule, and site inversion $I$ pins the phase.

\subsection{Translation and the selection rule}

With $TS^z_jT^{-1}=S^z_{j-1}$, indices modulo $L$,
\begin{align}
 T\Utw T^{-1}
 &=\exp\!\Big[i\frac{2\pi}{L}\sum_{j=0}^{L-1}j\,S^z_{j-1}\Big]
 \label{eq:tshift}\\
 &=\exp\!\Big[i\frac{2\pi}{L}\sum_{m=0}^{L-1}(m+1)S^z_{m}-i2\pi S^z_{L-1}\Big]
 \label{eq:tshift2}\\
 &=e^{i2\pi S^z_{\rm tot}/L}\;\Utw\;e^{-i2\pi S^z_{L-1}},
 \label{eq:tfactor}
\end{align}
with $S^z_{\rm tot}=\sum_mS^z_m$.  Equation~\eqref{eq:tshift2} follows from
the substitution $m=j-1$: the wrapped site $m=L-1$ enters
Eq.~\eqref{eq:tshift} with coefficient $0$ and would enter
$\sum_m(m+1)S^z_m$ with coefficient $L$, which the last term removes.
Equation~\eqref{eq:tfactor} holds because the terms of the exponent
commute.  For spin $\tfrac12$ the eigenvalues of $S^z_{L-1}$ are $\pm\tfrac12$, so
\begin{equation}
 e^{-i2\pi S^z_{L-1}}=-1,
 \label{eq:signhalf}
\end{equation}
and therefore
\begin{gather}
 T\Utw T^{-1}=\omega\,\Utw,\qquad \omega=-e^{i2\pi S^z_{\rm tot}/L},
 \label{eq:selection}\\
 \omega=e^{-i2\pi/3}\qquad(S^z_{\rm tot}=L/6).
 \label{eq:cvalue}
\end{gather}
In Eq.~\eqref{eq:selection} $\omega$ is the phase factor that translation gives the twist.  The lowest states of the sector are eigenstates of $T$ with momentum $k$ (SM, Sec.~S2),
\begin{equation}
 T|k\rangle=e^{ik}|k\rangle .
 \label{eq:momenta}
\end{equation}
Inserting $T^{-1}T=1$ on both sides of $\Utw$ and using
Eq.~\eqref{eq:selection},
\begin{align}
 \langle k_a|\Utw|k_b\rangle
 &=\langle k_a|T^{-1}(T\Utw T^{-1})T|k_b\rangle
 \nonumber\\
 &=\omega\,e^{i(k_b-k_a)}\langle k_a|\Utw|k_b\rangle,
 \label{eq:selrule}
\end{align}
because $T|k_b\rangle=e^{ik_b}|k_b\rangle$ and
$\langle k_a|T^{-1}=e^{-ik_a}\langle k_a|$.  A nonzero matrix element
therefore requires
\begin{equation}
 k_a=k_b-\tfrac{2\pi}{3}\pmod{2\pi}:
 \label{eq:selcond}
\end{equation}
the twist shifts the momentum by one step of $2\pi/3$.

With momentum eigenstates as the basis, Eq.~\eqref{eq:det} for $N=1$, $2$, and $3$ reads as follows.  For one state,
\begin{equation}
 N=1:\qquad \det Z=\langle k|\Utw|k\rangle=0,
 \label{eq:rank1}
\end{equation}
because $k_a=k_b$ violates Eq.~\eqref{eq:selcond}, and a superposition of
momentum states has an expectation value that is a combination of
off-diagonal elements and changes with the superposition.  For two states,
\begin{equation}
 N=2:\qquad \det Z=Z_{aa}Z_{bb}-Z_{ab}Z_{ba}=0,
 \label{eq:rank2}
\end{equation}
because a nonzero product $Z_{ab}Z_{ba}$ would require Eq.~\eqref{eq:selcond} in both directions,
\begin{equation}
 k_a=k_b-\tfrac{2\pi}{3},\qquad k_b=k_a-\tfrac{2\pi}{3}\pmod{2\pi},
 \label{eq:rank2cond}
\end{equation}
whose sum would give $4\pi/3\equiv0\pmod{2\pi}$, which is false.  For the three states of the multiplet, whose momenta are $0$ and $\pm2\pi/3$ (SM, Sec.~S2), ordered as
\begin{equation}
 k_0=0,\qquad k_1=-\tfrac{2\pi}{3},\qquad k_2=-\tfrac{4\pi}{3}\equiv\tfrac{2\pi}{3},
 \label{eq:ordering}
\end{equation}
Eq.~\eqref{eq:selcond} allows the ordered pairs $(a,b)=(1,0)$, $(2,1)$, and $(0,2)$:
\begin{gather}
 N=3:\qquad Z=\begin{pmatrix}0&0&z_2\\ z_0&0&0\\ 0&z_1&0\end{pmatrix},
 \qquad z_a=\langle k_{a+1}|\Utw|k_a\rangle,
 \label{eq:cyclematrix}\\
 \det Z=z_2\det\begin{pmatrix}z_0&0\\0&z_1\end{pmatrix}=z_0z_1z_2,
 \label{eq:detcycle}
\end{gather}
with indices modulo three and the determinant expanded along its first row,
whose single nonzero entry is $z_2$.  Under translation alone, Eqs.~\eqref{eq:rank1} and \eqref{eq:rank2} make the three-state determinant the lowest-rank invariant of the form~\eqref{eq:det} built from momentum eigenstates that does not vanish.  The quantity measured in this work is the rank-3 twist invariant $\gamma_3=-\arg\det Z$.  Inversion symmetry, treated next, pins its value and, because the rank is odd, reduces the determinant to a single entry of $Z$ up to a positive factor and the parity of the momentum-zero state, Eq.~\eqref{eq:factor}.  That entry is, up to a factor of two and a phase convention, the twist expectation value of either inversion eigenstate of the degenerate pair, so the invariant is read from one state, and the determinant remains the basis-free form of the invariant.

\subsection{Inversion and the pinned phase}

With $IS^z_jI^{-1}=S^z_{-j}$, indices modulo $L$, the
exponent of $\Utw$ transforms as
\begin{equation}
 \sum_{j=0}^{L-1}j\,S^z_{-j}=\sum_{m=1}^{L-1}(L-m)S^z_m
 =L\,(S^z_{\rm tot}-S^z_0)-\sum_{m=0}^{L-1}mS^z_m,
 \label{eq:invsum}
\end{equation}
by the substitution $m=-j$, under which $j=0$ contributes no term and
$j=1,\dots,L-1$ become $m=L-1,\dots,1$ with coefficient $L-m$.  The first
term of Eq.~\eqref{eq:invsum} gives the factor $e^{i2\pi(S^z_{\rm tot}-S^z_0)}$
and the second gives $\Utw^{-1}=\Utw^{\dagger}$.  With Eq.~\eqref{eq:signhalf}
applied to site $0$,
\begin{equation}
 I\Utw I^{-1}=\varphi\,\Utw^{\dagger},
 \qquad \varphi=e^{i2\pi S^z_{\rm tot}}e^{-i2\pi S^z_0}=-e^{i2\pi S^z_{\rm tot}}.
 \label{eq:invderiv}
\end{equation}
For $L=6$, $12$, and $18$ the sector value $S^z_{\rm tot}=L/6$ is an integer
and $\varphi=-1$.  Odd multiples of three, where $\varphi=+1$, are treated in
the SM, Sec.~S2.  Both phases preserve inversion, so $I$ maps the multiplet
onto itself,
\begin{equation}
 I|p_b\rangle=\sum_{a}W_{ab}|p_a\rangle,\qquad W\in U(3).
 \label{eq:W}
\end{equation}
Inserting $I^{-1}I$ on both sides of $\Utw$ and using
Eqs.~\eqref{eq:invderiv} and \eqref{eq:W},
\begin{align}
 Z_{ab}&=\langle p_a|I^{-1}(I\Utw I^{-1})I|p_b\rangle\nonumber\\
 &=\varphi\sum_{c,d}W^{*}_{ca}\,\langle p_c|\Utw^{\dagger}|p_d\rangle\,W_{db}
 \nonumber\\
 &=\varphi\,(W^{\dagger}Z^{\dagger}W)_{ab}.
 \label{eq:zinv}
\end{align}
Taking the determinant of both sides, with $\det W^{\dagger}\det W=1$ and
$\det Z^{\dagger}=(\det Z)^{*}$,
\begin{equation}
 \det Z=\varphi^{3}(\det Z)^{*}=-(\det Z)^{*},
 \label{eq:pinning}
\end{equation}
so $\det Z$ is purely imaginary and $\gamma_3=-\arg\det Z$ is $+\pi/2$ or
$-\pi/2$.  Which of the two occurs depends on $L$ and on the labeling convention of Eq.~\eqref{eq:twist}, and neither dependence distinguishes the two plateau phases (SM, Sec.~S2).  Both are removed by subtracting the reference phase $\gamma_{\rm ref}(L)$.  This is the invariant of Eq.~\eqref{eq:det} for the multiplet formed by the $uud$ product state and its two translations, where the product state has $S^z_j=+\tfrac12,+\tfrac12,-\tfrac12$ repeated from site $0$.  The three product states are eigenstates of $\Utw$, so the
reference phase is a closed-form number (SM, Sec.~S2),
\begin{equation}
 \gamma_{\rm ref}(L)=-\frac{\pi(L-5)}{2}\pmod{2\pi},
 \label{eq:gcl}
\end{equation}
equal to $-\pi/2$, $+\pi/2$, and $-\pi/2$ for $L=6$, $12$, and $18$.  The
normalized invariant
\begin{equation}
 \gt=\gamma_3-\gamma_{\rm ref}(L)\pmod{2\pi}\in\{0,\pi\}
 \label{eq:normalized}
\end{equation}
is the quantity reported in this work.  It is $0$ for the product-state multiplet by construction.  The exact diagonalization below gives $0$ on the $uud$ side of the transition and $\pi$ on the $00u$ side, including the exact $00u$ state at $\theta=1$.  As long as inversion symmetry and the gap above the multiplet persist, Eq.~\eqref{eq:pinning} holds at each $\theta$, so a change of $\gt$ requires $\det Z$ to pass through zero.  The other way for the invariant to change is a level crossing of the multiplet with the rest of the sector, at which the gap above the multiplet closes.  An odd number of cells $L/3$ forces a crossing, because the momentum-zero state has inversion parity $+1$ in the $uud$ phase and $(-1)^{L/3}$ in the exact $00u$ state (SM, Sec.~S2), while an even number leaves both ways open.  At $L=6$, $12$, $18$, and $24$, an even number of cells, the gap stays open and the determinant passes through zero (SM, Sec.~S1).  At $L=9$ and $15$, an odd number of cells, the multiplet crosses its complement and the determinant changes sign through the inversion parity of the momentum-zero state (SM, Sec.~S2).
\subsection{The single-state reduction}

Inversion maps momentum $k$ to $-k$.  It leaves the momentum-zero state in place, $I|k_0\rangle=\eta_0|k_0\rangle$ with $\eta_0=\pm1$.  It exchanges the degenerate pair, $I|k_1\rangle=e^{i\chi}|k_2\rangle$, with a phase $\chi$ set by the phase convention of the two states.  The pair therefore contains the two inversion eigenstates
\begin{gather}
 |e\rangle=\frac{|k_1\rangle+e^{i\chi}|k_2\rangle}{\sqrt2},\qquad
 |o\rangle=\frac{|k_1\rangle-e^{i\chi}|k_2\rangle}{\sqrt2},\nonumber\\
 I|e\rangle=|e\rangle,\qquad I|o\rangle=-|o\rangle,
 \label{eq:oddstate}
\end{gather}
both eigenstates of $H(\theta)$.  Equations~\eqref{eq:invderiv} and \eqref{eq:zinv} applied to the entries of Eq.~\eqref{eq:cyclematrix} give $z_0=\eta_0\varphi\,e^{-i\chi}z_2^{*}$ and $e^{-i\chi}z_1=\varphi\,(e^{-i\chi}z_1)^{*}$, and Eq.~\eqref{eq:selcond} leaves the pair with the single entry $z_1$, so that
\begin{gather}
 \langle e|\Utw|e\rangle=-\langle o|\Utw|o\rangle=\tfrac12e^{-i\chi}z_1,
 \label{eq:oddexp}\\
 \det Z=z_0z_1z_2=2\eta_0|z_2|^{2}\,\langle o|\Utw|o\rangle\qquad(\varphi=-1).
 \label{eq:factor}
\end{gather}
At $L=6$, $12$, and $18$, $\eta_0=+1$ at every coupling of this work and for the product-state multiplet of the reference phase (SM, Sec.~S2), so wherever $\det Z\neq0$
\begin{equation}
 \gamma_3=-\arg\langle o|\Utw|o\rangle=\pi-\arg\langle e|\Utw|e\rangle .
 \label{eq:oddlabel}
\end{equation}
The invariant is the twist phase of either inversion eigenstate of the pair, Eq.~\eqref{eq:oddexp}, the two differing by a sign, and its jump is the zero of the single entry $z_1$.  Such a pair exists if and only if the rank is odd (SM, Sec.~S2).  The momentum-zero state enters Eq.~\eqref{eq:factor} only through its parity $\eta_0$ and through the real factor $|z_2|^{2}$, which is positive at every coupling, so the pinned phase and its jump are carried by the pair at every size where $\eta_0$ does not change, which includes $L=6$, $12$, and $18$ (SM, Sec.~S2).

\subsection{The finite-size zero}

Exact diagonalization locates the zero of $z_1$ at $\theta^{*}=0.600$, $0.630$, $0.636$, and $0.638$ for $L=6$, $12$, $18$, and $24$, with $\gt=0$ below it and $\pi$ above it.  The zeros converge as $1/L^{2}$ to $\theta_c=0.640(1)$, against the estimate $0.57$ of Ref.~\cite{hida2005} from scaled-gap crossings on open chains (SM, Sec.~S1).  The hardware task is to measure the quantized invariant and to resolve its finite-size jump by interference.  The location of the phase boundary is a numerical matter, taken up in the Discussion.

\section{Interferometric measurement}

\subsection{The interferometer}

Both routes prepare the states with one loader, the circuit that prepares the multiplet states.  The ancilla qubit controls the twist and not the loader.  With $S^z_q=\tfrac12-n_q$,
where $n_q\in\{0,1\}$ is the computational bit of site $q$,
\begin{equation}
 \Utw=e^{i\Phi_0}\prod_{q=1}^{L-1}e^{-i2\pi qn_q/L},
 \qquad \Phi_0=\frac{\pi(L-1)}{2},
 \label{eq:twistdiag}
\end{equation}
so the controlled twist is a product of $L-1$ controlled-phase gates and one
phase gate on the ancilla (SM, Sec.~S4).

\begin{figure*}[p]
 \includegraphics[width=\textwidth]{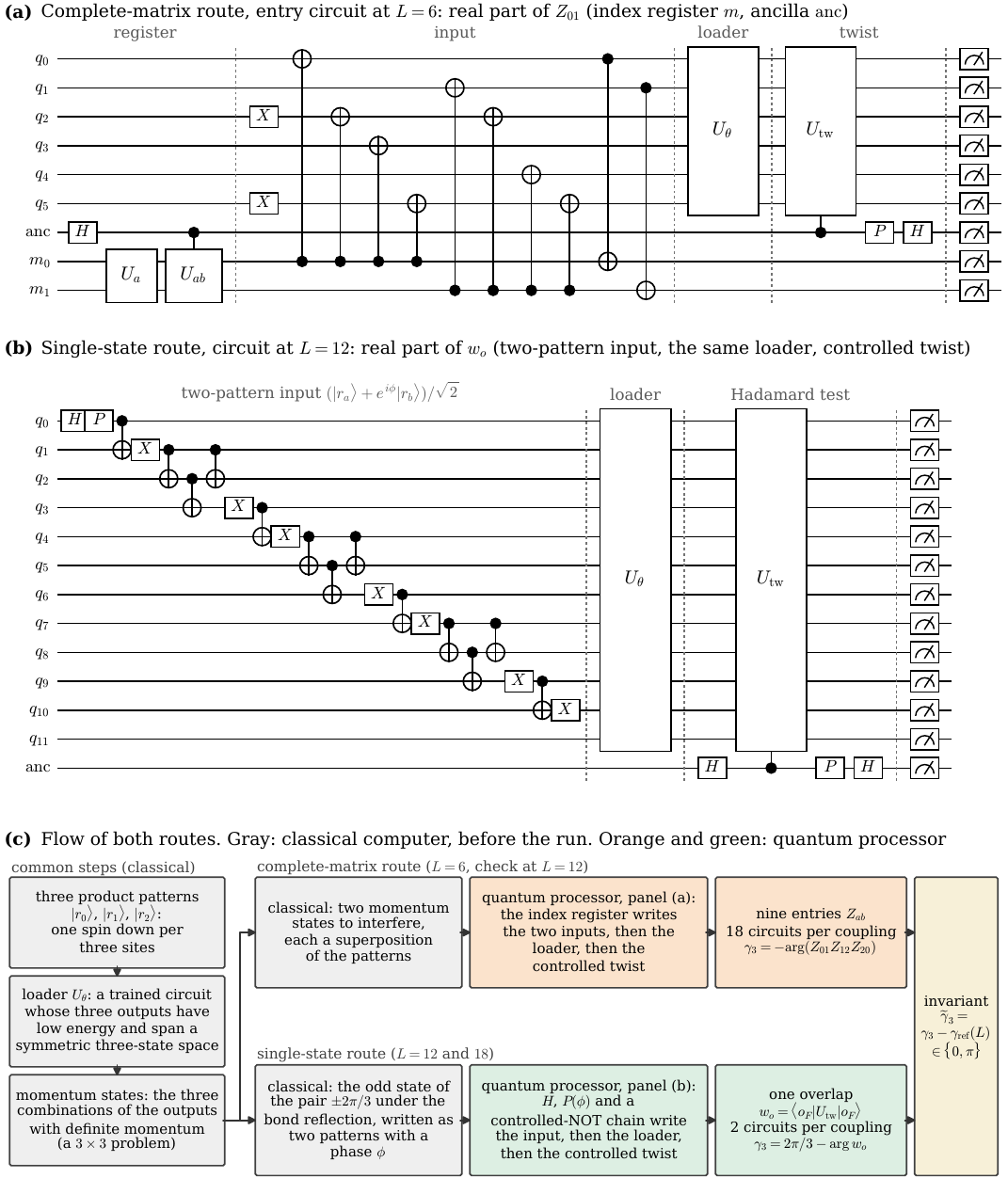}
 \caption{\textbf{Executed circuits and the flow of both routes.}  (a) Complete-matrix route at $L=6$ (nine qubits), the entry circuit of the sweep.  The index register $m$, prepared by $U_a$ and the controlled $U_{ab}$, writes one momentum input on each arm, Eqs.~\eqref{eq:branch2}--\eqref{eq:branchstate}, the shared loader $U_\theta$ is not controlled, and the ancilla controls $U_{ab}$ and the twist.  In both panels the controlled block $U_{\rm tw}$ holds the $L-1$ controlled phases of Eq.~\eqref{eq:twistdiag} and the gate $P$ on the ancilla its offset $\Phi_0$, so the twist is counted once.  The setting shown measures the real part of $Z_{01}$, and an $S^{\dagger}$ before the closing Hadamard gives the imaginary part.  (b) Single-state route at $L=12$ (13 qubits): the two-pattern input of Eq.~\eqref{eq:twopattern}, the same loader, and the Hadamard test of the twist, Eq.~\eqref{eq:wo}.  All qubits are measured in the computational basis.  (c) The flow of both routes.  Gray: the classical computer before the run.  Orange and green: the quantum processor.}
 \label{fig:circuit}
\end{figure*}

The data register is the $L$ qubits that hold the state.  With the ancilla in $(|0\rangle+|1\rangle)/\sqrt2$ and the data register in a state $|\chi_0\rangle$ or $|\chi_1\rangle$ according to the ancilla, the controlled twist acts as
\begin{equation}
 \frac{|0\rangle_{\rm anc}|\chi_0\rangle+|1\rangle_{\rm anc}|\chi_1\rangle}{\sqrt2}
 \;\to\;
 \frac{|0\rangle_{\rm anc}|\chi_0\rangle+|1\rangle_{\rm anc}\Utw|\chi_1\rangle}{\sqrt2},
 \label{eq:ctrl}
\end{equation}
and a Hadamard gate on the ancilla followed by a measurement of its $Z$
gives
\begin{equation}
 \langle Z_{\rm anc}\rangle_{\rm Re}=\operatorname{Re}\langle\chi_0|\Utw|\chi_1\rangle,
 \quad
 \langle Z_{\rm anc}\rangle_{\rm Im}=\operatorname{Im}\langle\chi_0|\Utw|\chi_1\rangle,
 \label{eq:hadamard}
\end{equation}
the second with an $S^{\dagger}$ gate on the ancilla before the Hadamard.
The loader $U_\theta$ acts on the data register and not on the ancilla, so for two product inputs $|r_0\rangle$ and $|r_1\rangle$,
\begin{equation}
 U_\theta\big(|0\rangle_{\rm anc}|r_0\rangle+|1\rangle_{\rm anc}|r_1\rangle\big)
 =|0\rangle_{\rm anc}U_\theta|r_0\rangle+|1\rangle_{\rm anc}U_\theta|r_1\rangle,
 \label{eq:loaderarms}
\end{equation}
and the uncontrolled loader carries a superposition of product inputs to a superposition of its outputs.  The two arms of the interferometer are two
loader outputs, and the ancilla controls the twist [Fig.~\ref{fig:circuit}].

\subsection{Loader and output basis}

The three orthogonal product inputs $|r_c\rangle$, $c=0,1,2$, are the three translations of a period-three pattern with one spin down per three sites, with $n_q=1$ for spin down: $|r_1\rangle$ is down on the sites $j\equiv0$, $|r_2\rangle$ on $j\equiv2$, and $|r_0\rangle$ on $j\equiv1\pmod3$ (SM, Sec.~S3).  The inputs pass through one shared loader per coupling, trained on the subspace energy of its three outputs,
\begin{equation}
 C(\theta)=\sum_{c=0}^{2}\langle r_c|U_\theta^{\dagger}H(\theta)U_\theta|r_c\rangle,
 \label{eq:cost}
\end{equation}
a subspace-search objective~\cite{nakanishi2019}, with the symmetry term of Eq.~\eqref{eq:costsym} below (SM, Sec.~S3).  The outputs span the multiplet but are not momentum eigenstates.  The three output states, placed as the columns of a matrix $F$, form the output basis.  They are evaluated exactly by applying the gates of the trained circuit in sequence to the state vector of each product input, the same arithmetic that evaluates the training energy.  The translation written in this basis is then diagonalized,
\begin{gather}
 F=(U_\theta|r_0\rangle,U_\theta|r_1\rangle,U_\theta|r_2\rangle),
 \label{eq:frameF}\\
 T_F=F^{\dagger}TF=R\,\mathrm{diag}(\tau_0,\tau_1,\tau_2)R^{-1},\qquad k_b=\arg\tau_b,
 \label{eq:TF}\\
 |p_b\rangle=\sum_{c}R_{cb}\,U_\theta|r_c\rangle
 =U_\theta\sum_{c}R_{cb}|r_c\rangle .
 \label{eq:frame}
\end{gather}
Here $R$ is the matrix of eigenvectors of $T_F$ and $k_b$, the argument of its eigenvalue $\tau_b$, the momentum of column $b$.  For the exact multiplet $|\tau_b|=1$, and for a trained span $T_F$ is a contraction whose eigenvalue moduli approach one as the span approaches the multiplet (SM, Sec.~S3).  This is a $3\times3$ problem on the outputs of the trained circuit, not a diagonalization of the Hamiltonian.  Each momentum state is the loader applied to a superposition of the product inputs whose coefficients are one column of $R$.  The exact eigenvectors enter neither the loader nor the output basis, and the basis does not feed back into the parameters.  The loader is trained as follows.  It is a fixed sequence of gates on the ring, six layers of two-qubit exchange and Ising gates with one angle each, closed by one rotation per site, and the same gates with the same angles act on each of the three product inputs (SM, Sec.~S3).  For a given set of angles the three outputs $U_\theta|r_c\rangle$ are computed on a classical computer by applying the gates to the state vector of each input.  Two numbers are formed from the outputs.  The first is their energy, Eq.~\eqref{eq:cost}.  The second measures how far the three outputs are from spanning a symmetric space: each output is translated by one site and mirrored, and the parts of the translated and mirrored states that lie outside the span of the three outputs are added up,
\begin{gather}
 C_\lambda(\theta)=C(\theta)+\lambda\sum_{S\in\{T,I_b\}}\sum_{c=0}^{2}\big\|(1-\Pi)\,SU_\theta|r_c\rangle\big\|^{2},\nonumber\\
 \lambda=\tfrac12,
 \label{eq:costsym}
\end{gather}
where $\Pi=FF^{\dagger}$ projects onto the span of the three outputs and $I_b$ is the reflection about the bond between sites $0$ and $1$, the product of the site inversion $I$ and the translation by one site.  The exact multiplet is mapped onto itself by both symmetries, so for it the second term is zero.  A low value of $C_\lambda$ therefore means three outputs of low energy that span a symmetric three-state space, which is what the momentum sorting of Eq.~\eqref{eq:TF} requires.  The gradient of $C_\lambda$ with respect to the angles is computed by the adjoint method, the angles are moved toward lower $C_\lambda$ by the L-BFGS method from four starting points, and the set of angles with the lowest $C_\lambda$ is kept (SM, Sec.~S3).  No eigenvector, twist value, or invariant enters at any step.

\subsection{Complete-matrix route}

The coefficients enter the circuit through a two-qubit index register $m$ with three used states, $|m_0\rangle=|01\rangle$, $|m_1\rangle=|10\rangle$, and $|m_2\rangle=|00\rangle$ (written as wire $m_0$, wire $m_1$).  For each column $b$ of $R$ the weight gate $U_b$ is a two-qubit unitary with
\begin{equation}
 U_b|00\rangle=\sum_{c=0}^{2}R_{cb}|m_c\rangle,
 \label{eq:Ub}
\end{equation}
completed to a unitary by Gram--Schmidt.  The entry circuit for the ordered pair $(a,b)$ uses $U_a$ on the register and, under the control of the ancilla,
\begin{equation}
 U_{ab}=U_bU_a^{\dagger}.
 \label{eq:Uab}
\end{equation}
Each entry circuit takes six numbers from the output basis, the columns $a$ and $b$ of $R$.  A Hadamard on the ancilla, $U_a$ on the register, and the controlled $U_{ab}$ leave
\begin{equation}
 \frac{1}{\sqrt2}\Big(|0\rangle_{\rm anc}\sum_cR_{ca}|m_c\rangle
 +|1\rangle_{\rm anc}\sum_cR_{cb}|m_c\rangle\Big)\otimes|000000\rangle,
 \label{eq:branch2}
\end{equation}
because $U_{ab}$ acts on the terms with $|1\rangle_{\rm anc}$ and on no others.  There $U_a^{\dagger}$ returns the register to $|00\rangle$ and $U_b$ writes column $b$.  Controlled-NOT gates from the register then write the pattern $|r_c\rangle$ on the data register of each term that carries $|m_c\rangle$: two $X$ gates write $|r_2\rangle$ on all terms, gates controlled by $m_0$ flip the sites where $|r_1\rangle$ differs from $|r_2\rangle$, and gates controlled by $m_1$ flip those where $|r_0\rangle$ differs,
\begin{equation}
 \frac{1}{\sqrt2}\Big(|0\rangle_{\rm anc}\sum_cR_{ca}|m_c\rangle|r_c\rangle
 +|1\rangle_{\rm anc}\sum_cR_{cb}|m_c\rangle|r_c\rangle\Big).
 \label{eq:branch3}
\end{equation}
Each gate acts on each term separately and leaves its amplitude unchanged, so the coefficients written on the register are now attached to the patterns.  Two controlled-NOT gates with data qubits as controls erase the register.  They work because each pattern has one distinguishing site that is occupied in that pattern and in no other: for the bits of sites $0$ and $1$, $n_0(r_c)=\delta_{c1}$ and $n_1(r_c)=\delta_{c0}$.  Hence $|m_c\rangle|r_c\rangle$ becomes $|00\rangle|r_c\rangle$ and the register factors out,
\begin{equation}
 \frac{1}{\sqrt2}\Big(|0\rangle_{\rm anc}\sum_cR_{ca}|r_c\rangle
 +|1\rangle_{\rm anc}\sum_cR_{cb}|r_c\rangle\Big)\otimes|00\rangle_m .
 \label{eq:branchstate}
\end{equation}
The shared loader acts on the data register of both arms without control.  By linearity and Eq.~\eqref{eq:frame} it carries each arm to its momentum state,
\begin{gather}
 U_\theta\sum_cR_{cb}|r_c\rangle=\sum_cR_{cb}\,U_\theta|r_c\rangle=|p_b\rangle,
 \label{eq:branch5}\\
 \frac{|0\rangle_{\rm anc}|p_a\rangle+|1\rangle_{\rm anc}|p_b\rangle}{\sqrt2}.
 \label{eq:branch6}
\end{gather}
The controlled twist and the closing Hadamard then give Eq.~\eqref{eq:hadamard} with $|\chi_0\rangle=|p_a\rangle$ and $|\chi_1\rangle=|p_b\rangle$,
\begin{equation}
 Z_{ab}=\langle p_a|\Utw|p_b\rangle
 =\langle Z_{\rm anc}\rangle_{\rm Re}+i\langle Z_{\rm anc}\rangle_{\rm Im},
 \label{eq:fullentry}
\end{equation}
for each ordered pair $(a,b)$: nine complex entries from eighteen circuits.  The index register is returned to $|00\rangle$ before the loader, so it leaves no record that distinguishes the components to spoil the interference (SM, Sec.~S5).  The ancilla carries the interferometric readout, and the data register is read for the sector selection.

The momentum labels are now taken in increasing order of $k$, $k_0=0$, $k_1=2\pi/3$, $k_2=4\pi/3\equiv-2\pi/3$, the reverse of the order of Eq.~\eqref{eq:ordering}.  In this order Eq.~\eqref{eq:selcond} allows the entries $(0,1)$, $(1,2)$, and $(2,0)$, and the determinant phase is estimated from them,
\begin{equation}
 \gamma_3^{\rm cyc}=-\arg\!\big[Z_{01}Z_{12}Z_{20}\big],
 \label{eq:cycle}
\end{equation}
the superscript denoting the cycle estimator.  The cyclic permutation has sign $+1$, so Eq.~\eqref{eq:cycle} is Eq.~\eqref{eq:detcycle} evaluated on the measured entries.  The six entries that Eq.~\eqref{eq:selcond} forbids are measured as well and serve as a null test.

\begin{figure*}[t]
 \includegraphics[width=\textwidth]{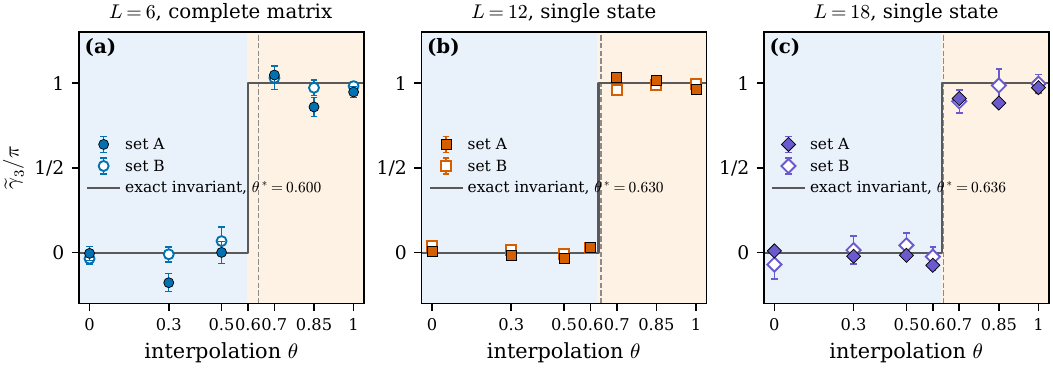}
 \caption{\textbf{The quantized invariant at three sizes.}  The normalized invariant, Eq.~\eqref{eq:normalized}, against the interpolation parameter, from all shots, on two sets of physical qubits (filled: set A, open: set B).  (a) $L=6$, complete-matrix route, Eq.~\eqref{eq:cycle}, at the six couplings where the invariant is defined.  At $\theta=0.6$, the finite-size zero of $L=6$, the pair entry vanishes and the invariant has no value.  (b) $L=12$ and (c) $L=18$, single-state route, Eq.~\eqref{eq:oddreport}.  Steps: the exact invariant of each size.  Dashed: $\theta_c=0.640$.  Shading: the $uud$ side (blue) and the $00u$ side (orange).  Error bars: one bootstrap standard deviation.  Every point is at its measured coupling.}
 \label{fig:result}
\end{figure*}

\subsection{Single-state route}

This route prepares one inversion eigenstate of the degenerate pair and reads its twist expectation value.  Either eigenstate serves, Eq.~\eqref{eq:oddexp}, and the circuits use the odd one, prepared as the odd eigenstate of the bond-centered reflection $I_b$ of Eq.~\eqref{eq:costsym}, which differs from $|o\rangle$ of Eq.~\eqref{eq:oddstate} by a momentum phase that Eq.~\eqref{eq:oddreport} accounts for.  The loader supplies it without an eigenvector, as follows.

The output basis of Eq.~\eqref{eq:frame} contains two states with momenta $+2\pi/3$ and $-2\pi/3$, $|p_+\rangle$ and $|p_-\rangle$, the loader's version of the degenerate pair.  Each is the loader applied to a superposition of the three patterns whose coefficients are one column of $R$.  Let $P_\pm=(|p_+\rangle,|p_-\rangle)$ hold the two states and $R_\pm$ the two columns.  The circuits use the reflection about the bond between sites $0$ and $1$, $I_b:S^z_j\mapsto S^z_{1-j}$, the product $IT$ of the site inversion and the translation by one site.  Like $I$ it reverses momentum and maps the pair onto itself, so within the pair it is the $2\times2$ matrix $W_\pm=P_\pm^{\dagger}I_bP_\pm$ with entries $\langle p_a|I_b|p_b\rangle$, evaluated in exact arithmetic from the trained circuit as the basis itself is.  For the exact multiplet $W_\pm$ has the eigenvalues $+1$ and $-1$, and the odd state is its eigenvector for $-1$.  For a trained loader the odd state of the output basis is the eigenvector of the Hermitian part of $W_\pm$ with the lowest eigenvalue,
\begin{gather}
 \tfrac12(W_\pm+W_\pm^{\dagger})\,u=w_{\min}\,u,\nonumber\\
 |o_F\rangle=P_\pm u/\|P_\pm u\|,\qquad P_\pm u=u_+|p_+\rangle+u_-|p_-\rangle,
 \label{eq:oddframe}
\end{gather}
with $w_{\min}=-1$ for the exact multiplet.  For a trained span the two columns of $P_\pm$ are not orthogonal, so for unit $u$ the reflection expectation value of the normalized state is $\langle o_F|I_b|o_F\rangle=w_{\min}/\|P_\pm u\|^{2}$, and it lies within $0.045$ of $-1$ for every loader used (SM, Sec.~S3).  Inserting Eq.~\eqref{eq:frame} for $|p_\pm\rangle$ writes the odd state as the loader applied to one superposition of the three patterns,
\begin{equation}
 |o_F\rangle=U_\theta\sum_{c=0}^{2}\kappa_c|r_c\rangle,\qquad \kappa=R_\pm u/\|R_\pm u\| .
 \label{eq:oddinput}
\end{equation}
For every loader used one of the three coefficients $\kappa_c$ is below $0.01$ in magnitude (SM, Sec.~S3), so the input of the loader is two patterns with a relative phase $\phi=\arg(\kappa_b/\kappa_a)$,
\begin{equation}
 |\chi_o\rangle=\frac{|r_a\rangle+e^{i\phi}|r_b\rangle}{\sqrt2}.
 \label{eq:twopattern}
\end{equation}
The circuit writes this input as follows.  The two patterns are product states that differ on a set of sites.  A Hadamard gate and a phase gate put the first of these sites, $d_1$, into $(|0\rangle+e^{\pm i\phi}|1\rangle)/\sqrt2$ while every other site stays up, and a chain of controlled-NOT and $X$ gates along the ring copies the bit of $d_1$ to the other sites of the set, so that the component with $d_1$ up carries $|r_a\rangle$ and the component with $d_1$ down carries $|r_b\rangle$ with the phase,
\begin{equation}
 \frac{|0\rangle_{d_1}+e^{\pm i\phi}|1\rangle_{d_1}}{\sqrt2}\otimes|0\cdots0\rangle
 \;\to\;|\chi_o\rangle ,
 \label{eq:ladder2}
\end{equation}
with no approximation, thirteen controlled-NOT gates at $L=12$ and twenty-one at $L=18$ [Fig.~\ref{fig:circuit}(b) and SM, Sec.~S4].  The loader, which is not controlled, then carries $|\chi_o\rangle$ to $U_\theta|\chi_o\rangle$ on both arms of the interferometer, the state $|o_F\rangle$ up to the dropped coefficient, so the Hadamard test of Eq.~\eqref{eq:hadamard} with $|\chi_0\rangle=|\chi_1\rangle=U_\theta|\chi_o\rangle$ returns the twist expectation value of the odd state as prepared,
\begin{equation}
 w_o=\langle o_F|\Utw|o_F\rangle
 =\langle Z_{\rm anc}\rangle_{\rm Re}+i\langle Z_{\rm anc}\rangle_{\rm Im},
 \label{eq:wo}
\end{equation}
one circuit for the real part and one with an $S^{\dagger}$ gate for the imaginary part, on $L+1$ qubits.  The bond-centered reflection acts on the pair as $I_b|k_1\rangle=e^{i(\chi+k_1)}|k_2\rangle$, because $I_b=IT$ and $T|k_1\rangle=e^{ik_1}|k_1\rangle$, so its odd eigenstate is $|o_b\rangle=(|k_1\rangle-e^{i(\chi+k_1)}|k_2\rangle)/\sqrt2$ and, by the steps that give Eq.~\eqref{eq:oddexp}, $\langle o_b|\Utw|o_b\rangle=e^{-ik_1}\langle o|\Utw|o\rangle=e^{i2\pi/3}\langle o|\Utw|o\rangle$ with $k_1=-2\pi/3$ of Eq.~\eqref{eq:ordering}.  By Eq.~\eqref{eq:oddlabel} and the normalization of Eq.~\eqref{eq:normalized}, the invariant read from the measured overlap is
\begin{equation}
 \gt=-\arg w_o-\gamma_{\rm ref}(L)+\tfrac{2\pi}{3}\pmod{2\pi},
 \label{eq:oddreport}
\end{equation}
with the reference phase of Eq.~\eqref{eq:gcl}.  Equivalently $\gt=\arg u_{\rm ref}(L)-\arg w_o$, where $u_{\rm ref}(L)$ is the phase factor of the same overlap for the product-state multiplet of the reference phase, an overlap of modulus $\tfrac12$ with phase factor $e^{i\pi/6}$ at $L=12$ and $e^{-i5\pi/6}$ at $L=18$, the form in which the tables of the SM were evaluated.  Because $I_b\Utw I_b^{-1}=e^{i2\pi S^z_{\rm tot}/L}\Utw^{\dagger}=e^{i\pi/3}\Utw^{\dagger}$, the measured $\arg w_o$ is $\pi/6$ modulo $\pi$, where $\arg\langle o|\Utw|o\rangle$ is $\pi/2$ modulo $\pi$.  The exact arithmetic gives the distance of the invariant of Eq.~\eqref{eq:oddreport}, evaluated on each circuit used, from the exact invariant, at most $0.013\pi$ (SM, Sec.~S3).  The two routes read the same determinant in two bases, Eqs.~\eqref{eq:basisdet} and \eqref{eq:factor}.  The circuits of both routes have 9 to 19 qubits and 228 to 510 native two-qubit gates after compilation to the quantum processor (SM, Secs.~S5 and S6).

\begin{figure}[t]
 \centering
 \includegraphics[width=\columnwidth]{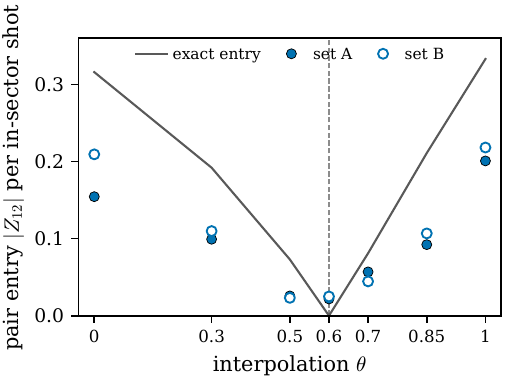}
 \caption{\textbf{The pair entry at $L=6$.}  The measured magnitude of $Z_{12}$ per in-sector shot, the sector-selected magnitude divided by the mean in-sector fraction of the eighteen circuits of that coupling and set (SM, Sec.~S6), on the two sets of qubits against the interpolation parameter, and the exact entry of the submitted circuits (line).  The entry falls to the shot-noise level at the finite-size zero $\theta^{*}=0.600$ (dashed).}
 \label{fig:pairentry}
\end{figure}

\begin{figure}[t]
 \centering
 \includegraphics[width=0.74\columnwidth]{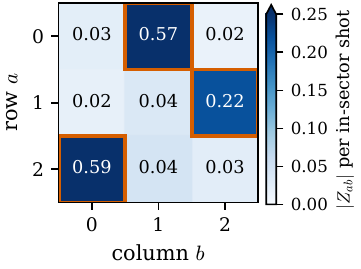}
 \caption{\textbf{The nine entries at $L=6$.}  The measured magnitude $|Z_{ab}|$ per in-sector shot of each entry at $\theta=1.0$ on set B, in the momentum order $k=0$, $2\pi/3$, $4\pi/3\equiv-2\pi/3$.  Orange boxes mark the three cycle entries, whose exact magnitudes are $0.94$, $0.33$, and $0.94$.  The six other entries are forbidden by the selection rule.}
 \label{fig:l6matrix}
\end{figure}

\section{Results}

\begin{figure}[t]
 \centering
 \includegraphics[width=\columnwidth]{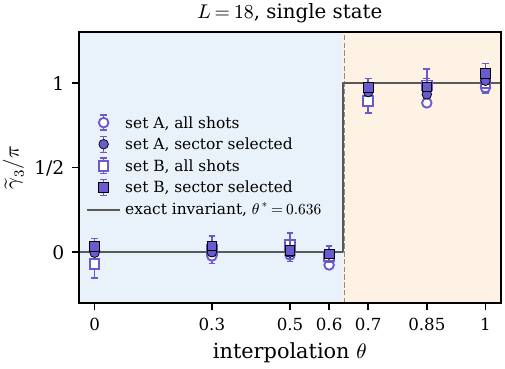}
 \caption{\textbf{Sector selection changes no pinned value.}  The invariant at $L=18$ from all shots (open) and from the shots whose data register lies in the sector $S^z_{\rm tot}=L/6$ (filled), on both sets of qubits (circles: set A, squares: set B).  Step: the exact invariant.  Error bars: one bootstrap standard deviation.}
 \label{fig:filter}
\end{figure}

Figure~\ref{fig:result} shows the invariant at the three sizes.  At every coupling where it is defined and on both sets of qubits it lies at the predicted pinned value, and the jump is resolved at every size, between $\theta=0.5$ and $0.7$ at $L=6$ and between $0.6$ and $0.7$ at $L=12$ and $18$.  The measured values lie within $0.07\pi$ of the exact invariant of the submitted circuits at $L=6$, except at two couplings on one set of qubits, where a systematic rotation of the weak pair entry moves them by up to $0.18\pi$, within $0.05\pi$ at $L=12$, and within $0.12\pi$ at $L=18$ (SM, Secs.~S5 and S6).  At $L=6$ the pair entry falls to the shot-noise level at the finite-size zero, and the six entries that Eq.~\eqref{eq:selcond} forbids stay below $0.05$ at every coupling [Figs.~\ref{fig:pairentry} and \ref{fig:l6matrix}].  Restricting the analysis to the shots whose data register lies in the sector $S^z_{\rm tot}=L/6$ changes no pinned value [Fig.~\ref{fig:filter}], and the nine entries read at $L=12$ at two couplings reproduce the selection rule and the pinned value (SM, Sec.~S7).

\section{Discussion}

The rank of the invariant is not chosen but fixed by symmetry.  The magnetization fixes the momentum step of the twist, Eq.~\eqref{eq:selection}.  The step makes the six elements of $Z$ outside the three-cycle vanish, Eq.~\eqref{eq:cyclematrix}, and makes the three-state determinant the lowest-rank invariant built from momentum eigenstates that does not vanish under translation alone.  Inversion pins the phase of the cycle product, Eq.~\eqref{eq:pinning}, and, because the rank is odd, reduces the determinant to the twist expectation value of one inversion eigenstate of the degenerate pair, Eq.~\eqref{eq:factor}.  The construction is not specific to this chain.  For a gapped phase that breaks translation to period $n$, keeps inversion, and has a twist momentum step $2\pi r/n$ with $r$ coprime to $n$, the selection rule makes $n$ the lowest rank at which the determinant built from momentum eigenstates does not vanish under translation alone, inversion pins its phase where the determinant is nonzero, and the normalized invariant is defined there.    The Hida--Affleck ring is the lowest odd-rank setting in which two such phases meet, so that the invariant has a jump to resolve.  On the twelve-site open chain the boundaries remove the multiplet and the twist phase of the unique ground state is zero in both phases (SM, Sec.~S2).  In the $00u$ phase the gap above that state is the splitting of the two end configurations of Hida and Affleck, a singlet at one end and a polarized spin at the other against its mirror image, which closes exponentially with $L$~\cite{hida2005} and is $0.11$ at twelve sites.  The multiplet and its invariant exist on the ring.

\begin{figure}[t]
 \centering
 \includegraphics[width=\columnwidth]{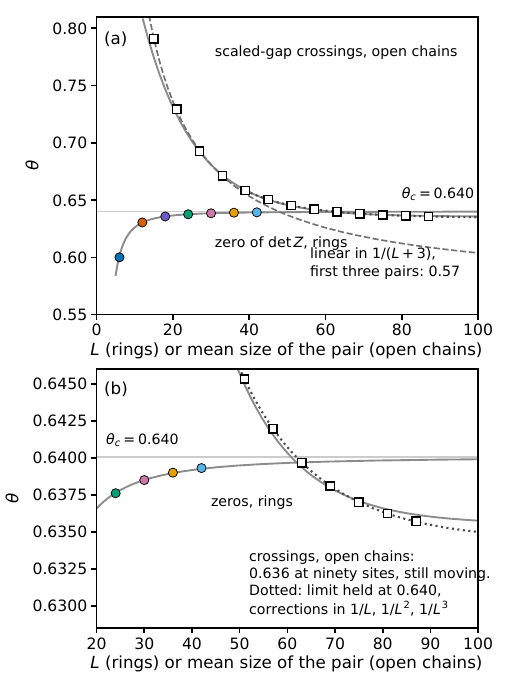}
 \caption{\textbf{The transition point from two estimators.}  (a) This work: the zero $\theta^{*}(L)$ of the determinant on rings of $L$ sites (circles, exact diagonalization to $L=24$ and the density-matrix renormalization group beyond) with the fit $0.640-1.39/L^{2}$ (line).  Ref.~\cite{hida2005}: the crossing of the scaled gaps of open chains of $L$ and $L+6$ sites (squares, at $L+3$), reproduced at their sizes and carried to ninety sites, with an exponential fit (line) and the straight line in $1/(L+3)$ through the first three pairs that gives the published $0.57$ (dashed).  (b) The same data near the transition.  The ring zeros reach $0.640$.  The crossings are at $0.636$ at ninety sites and still moving.  Dotted: the crossings from $39$ to $87$ sites fitted with the limit held at $0.640$ and corrections in $1/L$, $1/L^{2}$, and $1/L^{3}$.}
 \label{fig:transition}
\end{figure}

The determinant zeros locate the transition.  The zeros from $L=6$ to $42$ converge as $1/L^{2}$ to $\theta_c=0.640(1)$, on a line fitted to $L=12$ to $42$ [Fig.~\ref{fig:transition}].  Hida and Affleck estimated $0.57$ from the crossings of scaled gaps on open chains of up to thirty sites, extrapolated linearly in $1/(L+3)$~\cite{hida2005}.  The same crossings, reproduced here and carried to ninety sites, leave that line, reach $0.636$ at the largest size, and are still moving.  With their limit held at $0.640$, corrections in $1/L$, $1/L^{2}$, and $1/L^{3}$ fit them to $2\times10^{-5}$, so the two estimators agree, and the ring zeros are the ones that have converged at the sizes reached (SM, Sec.~S1).

\begin{figure}[t]
\centering
\includegraphics[width=\columnwidth]{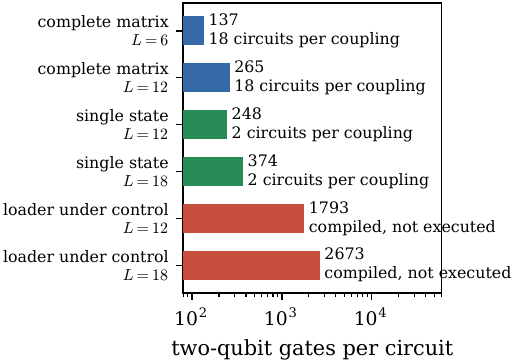}
\caption{\textbf{Two-qubit gates per circuit} for the loaders as executed, under identical transpilation settings (all-to-all connectivity, the basis of CZ and single-qubit gates, optimization level 3): the complete-matrix route at $L=6$ and $12$ (18 circuits per coupling), the single-state route at $L=12$ and $18$ (2 circuits per coupling), and the same loaders placed under ancilla control, the alternative that this architecture avoids (compiled, not executed).}
\label{fig:resources}
\end{figure}

The architecture is that of the rank-2 companion experiment on the $J_1$--$J_2$ chain at zero field~\cite{paper0}: one uncontrolled loader prepares the states, and the ancilla controls the twist only.  Two elements are added here.  The index register of the complete-matrix route writes a different input on each arm, so that an entry between two momentum states is read directly, and the single-state route uses the reduction of Eq.~\eqref{eq:factor}, so that one overlap replaces nine at two and three times the register size.  The single-state circuits have 248 and 374 two-qubit gates at $L=12$ and $18$ before routing, against 1,793 and 2,673 for the same loader under ancilla control [Fig.~\ref{fig:resources} and SM, Sec.~S6].  Symmetry also conditions the signal: in the momentum basis the determinant phase is the sum of three resolved order-one phases, Eq.~\eqref{eq:cycle}, whereas a generic basis must extract the phase of a noise-attenuated dense determinant.  The loaders were trained on Eq.~\eqref{eq:costsym} without any eigenvector, and the pinned value stayed correct down to multiplet weights of $0.69$ at $L=12$ and $0.56$ at $L=18$ (SM, Sec.~S3).

Both demonstrations are at sizes where exact diagonalization checks the result.  The series ends at $L=18$ because the ring must be routed beyond the processor's twelve-qubit loops.

In conclusion, we have measured the rank-3 twist invariant of an interacting ground-state multiplet on a quantum processor.  The nearest prior constructions are the loop determinants of a multiplet~\cite{wilczek1984,mm2018} and the modulus bound on the projected twist matrix of Tada~\cite{tada2026}, and the nearest prior measurement is the rank-2 companion~\cite{paper0}.  The measurement used the complete projected twist matrix at $L=6$ and the twist phase of a single inversion eigenstate of the pair, Eq.~\eqref{eq:oddlabel}, at $L=12$ and $18$.  At $L=6$ the entry that carries the jump fell to the shot-noise level at the finite-size zero.  The processors returned the invariant at the correct inversion-pinned value at every coupling and size, and the quantized jump across the plateau transition of the Hida--Affleck ring was resolved at each of the three sizes.

\begin{acknowledgments}
The author acknowledges the use of IBM Quantum services.  The views expressed
are those of the author and do not reflect the official policy or position of
IBM or the IBM Quantum team.
\end{acknowledgments}

\emph{Data and code availability.}  Raw counts, job identifiers, analysis
code, loader parameters, and the submitted circuits are available from the
author on reasonable request.


\begin{thebibliography}{99}
\bibitem{satzinger2021} K.~J.~Satzinger et al.,
Science \textbf{374}, 1237 (2021); arXiv:2104.01180.

\bibitem{kim2023} Y.~Kim et al.,
Nature \textbf{618}, 500 (2023).

\bibitem{smith2022} A.~Smith, B.~Jobst, A.~G.~Green, and F.~Pollmann,
Phys. Rev. Research \textbf{4}, L022020 (2022); arXiv:1910.05351.

\bibitem{xiao2023} X.~Xiao, J.~K.~Freericks, and A.~F.~Kemper,
Quantum \textbf{7}, 987 (2023); arXiv:2101.07283.

\bibitem{kumaran2024} K.~Kumaran et al., npj Quantum Inf. (2026), doi:10.1038/s41534-026-01421-w; arXiv:2412.19786.

\bibitem{pennington2026} T.~Pennington et al.,
npj Quantum Inf. \textbf{12}, 141 (2026); arXiv:2603.06325.

\bibitem{herrmann2022} J.~Herrmann et al.,
Nat. Commun. \textbf{13}, 4144 (2022); arXiv:2109.05909.

\bibitem{sun2023} R.-Y.~Sun, T.~Shirakawa, and S.~Yunoki,
Phys. Rev. B \textbf{108}, 075127 (2023); arXiv:2303.17187.

\bibitem{will2025} M.~Will et al.,
Nature \textbf{645}, 348 (2025); arXiv:2501.18461.

\bibitem{abdumalikov2013} A.~A.~Abdumalikov Jr. et al.,
Nature \textbf{496}, 482 (2013); arXiv:1304.5186.

\bibitem{zheng2022} W.~Zheng et al., arXiv:2209.12359.

\bibitem{hida2005} K.~Hida and I.~Affleck, J. Phys. Soc. Jpn. \textbf{74}, 1849 (2005); arXiv:cond-mat/0501697.

\bibitem{okunishi2003} K.~Okunishi and T.~Tonegawa,
J. Phys. Soc. Jpn. \textbf{72}, 479 (2003); arXiv:cond-mat/0211458.

\bibitem{oya1997} M.~Oshikawa, M.~Yamanaka, and I.~Affleck,
Phys. Rev. Lett. \textbf{78}, 1984 (1997); arXiv:cond-mat/9610168.

\bibitem{resta1998} R.~Resta,
Phys. Rev. Lett. \textbf{80}, 1800 (1998); arXiv:cond-mat/9709306.

\bibitem{nakamura2002} M.~Nakamura and J.~Voit, Phys. Rev. B \textbf{65}, 153110 (2002); arXiv:cond-mat/0106043.

\bibitem{lsm1961} E.~Lieb, T.~Schultz, and D.~Mattis, Ann. Phys. (N.Y.) \textbf{16}, 407 (1961).

\bibitem{nakamuratodo2002} M.~Nakamura and S.~Todo, Phys. Rev. Lett. \textbf{89}, 077204 (2002); arXiv:cond-mat/0112377.

\bibitem{wilczek1984} F.~Wilczek and A.~Zee,
Phys. Rev. Lett. \textbf{52}, 2111 (1984).

\bibitem{mm2018} I.~Maruyama and S.~Miyahara, J. Phys. Soc. Jpn. \textbf{87}, 123703 (2018); arXiv:1808.10138.

\bibitem{tada2026} Y.~Tada, Phys. Rev. B \textbf{113}, 235118 (2026); arXiv:2507.08294.

\bibitem{nakanishi2019} K.~M.~Nakanishi, K.~Mitarai, and K.~Fujii,
Phys. Rev. Research \textbf{1}, 033062 (2019); arXiv:1810.09434.



\bibitem{paper0} D.~Liu and P.~Sengupta, ``Interferometric measurement of a quantized rank-2 twist invariant in a frustrated quantum magnet,''
arXiv:2611.35342.





\bibitem{tan2025} K.~C.~Tan, D.~Liu, K.~Bharti, D.~Bhowmick, and
P.~Sengupta, Phys. Rev. B \textbf{112}, 014108 (2025).

\end{thebibliography}
\end{document}

\title{Supplemental Material: Direct interferometric measurement of a
quantized rank-3 many-body twist invariant across a magnetization-plateau transition}

\author{Deren~Liu}
\affiliation{Nanyang Technological University, Singapore}
\date{\today}
\maketitle

\renewcommand{\thefigure}{S\arabic{figure}}
\renewcommand{\thetable}{S\arabic{table}}
\renewcommand{\theequation}{S\arabic{equation}}

\section{S1. Hamiltonian, exact end points, and numerical checks}

This section collects the exact facts about the model that the main text uses: the Hamiltonian, its two end points with the exact projector form at $\theta=1$, and the exact-diagonalization location of the transition.  For periodic chains of length $L$ a multiple of three, the Hida--Affleck interpolation of main-text Eq.~(1) is
\begin{align}
H(\theta)=\frac{1}{24}\sum_{i=0}^{L-1}\Big[&30\,{\bm S}_i\!\cdot{\bm S}_{i+1}
 +20\,{\bm S}_i\!\cdot{\bm S}_{i+2}
 +10\theta\,{\bm S}_i\!\cdot{\bm S}_{i+3}\nonumber\\
 &+8\theta\big(
 ({\bm S}_i\!\cdot{\bm S}_{i+1})
 ({\bm S}_{i+2}\!\cdot{\bm S}_{i+3})
 +({\bm S}_i\!\cdot{\bm S}_{i+2})
 ({\bm S}_{i+1}\!\cdot{\bm S}_{i+3})\nonumber\\
 &\hspace{28mm}+({\bm S}_i\!\cdot{\bm S}_{i+3})
 ({\bm S}_{i+1}\!\cdot{\bm S}_{i+2})\big)\Big],
\label{eq:ha}
\end{align}
with $\bm S_i$ the spin-$\tfrac12$ operators, $\theta$ the interpolation parameter, site indices understood modulo $L$, and $S^z_{\rm tot}=\sum_iS^z_i$ the total magnetization.  At $\theta=0$ this is $1.25$ times the $J_1$--$J_2$ chain Hamiltonian $H_{J_1J_2}=J_1\sum_i\bm S_i\!\cdot\!\bm S_{i+1}+J_2\sum_i\bm S_i\!\cdot\!\bm S_{i+2}$ at $J_2/J_1=2/3$.  At $\theta=1$ the Hamiltonian is a sum of projectors, and this section derives that form, its constant, and its exact ground states.  For the four
consecutive sites $i,\dots,i+3$ define
\begin{gather}
 {\bm J}_i=\sum_{r=0}^{3}{\bm S}_{i+r},
 \qquad
 A_i=\sum_{0\le r<s\le3}{\bm S}_{i+r}\!\cdot\!{\bm S}_{i+s},
 \label{eq:TA}\\
 B_i=({\bm S}_i\!\cdot\!{\bm S}_{i+1})({\bm S}_{i+2}\!\cdot\!{\bm S}_{i+3})
 +({\bm S}_i\!\cdot\!{\bm S}_{i+2})({\bm S}_{i+1}\!\cdot\!{\bm S}_{i+3})
 \nonumber\\
 \quad+({\bm S}_i\!\cdot\!{\bm S}_{i+3})({\bm S}_{i+1}\!\cdot\!{\bm S}_{i+2}).
 \label{eq:B}
\end{gather}
Since ${\bm S}^2=\tfrac34$ for spin $\tfrac12$,
\begin{equation}
 {\bm J}_i^{2}=\sum_{r=0}^{3}{\bm S}_{i+r}^{2}+2A_i=3+2A_i .
 \label{eq:T2}
\end{equation}
Four spins $\tfrac12$ have total spin $J\in\{0,1,2\}$, so ${\bm J}_i^{2}$ has the eigenvalues $J(J+1)\in\{0,2,6\}$, and
\begin{equation}
 P_i\equiv\tfrac{1}{24}\,{\bm J}_i^{2}\big({\bm J}_i^{2}-2\big)
 \label{eq:Pdef}
\end{equation}
has the eigenvalues $0$, $0$, and $1$ on $J=0$, $1$, and $2$.  $P_i$ is the
projector onto total spin two of the four sites.  By Eq.~\eqref{eq:T2},
\begin{equation}
 24P_i=(3+2A_i)(1+2A_i)=3+8A_i+4A_i^{2}.
 \label{eq:Pexp}
\end{equation}
The square $A_i^{2}$ is reduced with two identities for spin $\tfrac12$,
valid for distinct sites $a$, $b$, $c$ and following from
$S^{\alpha}S^{\beta}=\tfrac14\delta^{\alpha\beta}
+\tfrac{i}{2}\epsilon^{\alpha\beta\gamma}S^{\gamma}$:
\begin{gather}
 ({\bm S}_a\!\cdot\!{\bm S}_b)^{2}=\tfrac{3}{16}-\tfrac12\,{\bm S}_a\!\cdot\!{\bm S}_b,
 \label{eq:sq}\\
 ({\bm S}_a\!\cdot\!{\bm S}_b)({\bm S}_a\!\cdot\!{\bm S}_c)
 +({\bm S}_a\!\cdot\!{\bm S}_c)({\bm S}_a\!\cdot\!{\bm S}_b)
 =\tfrac12\,{\bm S}_b\!\cdot\!{\bm S}_c .
 \label{eq:share}
\end{gather}
Writing $A_i=\sum_pX_p$ over the six pairs $p$ of the window,
$A_i^{2}=\sum_pX_p^{2}+\sum_{p\neq q}X_pX_q$.  The six squares give
$\tfrac{9}{8}-\tfrac12A_i$ by Eq.~\eqref{eq:sq}.  By Eq.~\eqref{eq:share}, the twelve unordered pairs of pairs that share one site give $\tfrac12$ times the bond of the two other sites.  Each bond of the window arises in this way from two choices of the shared site, so these terms sum to $A_i$.  The
three pairs of disjoint pairs commute and give $2B_i$.  Hence
\begin{gather}
 A_i^{2}=\tfrac{9}{8}+\tfrac12A_i+2B_i,
 \label{eq:A2}\\
 24P_i=\tfrac{15}{2}+10A_i+8B_i .
 \label{eq:P24}
\end{gather}
Summing over the $L$ windows, a bond at distance $d\in\{1,2,3\}$ lies in
$4-d$ windows, so
\begin{equation}
 \sum_{i}A_i=3\sum_{j}{\bm S}_j\!\cdot\!{\bm S}_{j+1}
 +2\sum_{j}{\bm S}_j\!\cdot\!{\bm S}_{j+2}
 +\sum_{j}{\bm S}_j\!\cdot\!{\bm S}_{j+3},
 \label{eq:windows}
\end{equation}
and Eqs.~\eqref{eq:P24} and \eqref{eq:windows} give, by comparison with
Eq.~\eqref{eq:ha} at $\theta=1$,
\begin{gather}
 \sum_{i}P_i=H(1)+\frac{5L}{16},
 \label{eq:H1P}\\
 H(\theta)=(1-\theta)\,H(0)+\theta\Big[\sum_{i}P_i-\frac{5L}{16}\Big].
 \label{eq:Hinterp}
\end{gather}
Equation~\eqref{eq:H1P} was verified at $L=6$ as an identity between the two
$64\times64$ matrices, to $10^{-16}$.  Each $P_i$ is positive semidefinite, so $H(1)\ge-5L/16$, with equality on the states annihilated by all $P_i$.
For the product state
\begin{equation}
 |00u\rangle=\bigotimes_{\ell=0}^{L/3-1}
 \frac{|\uparrow\downarrow\rangle-|\downarrow\uparrow\rangle}{\sqrt2}\bigg|_{3\ell,\,3\ell+1}
 \otimes|\uparrow\rangle_{3\ell+2}
 \label{eq:00u}
\end{equation}
each window of four consecutive sites contains one singlet pair
$\{3\ell,3\ell+1\}$, on which $({\bm S}_{3\ell}+{\bm S}_{3\ell+1})|00u\rangle=0$.
With ${\bm S}_{\rm rest}$ the sum of the two remaining spins of the window,
\begin{equation}
 {\bm J}_i^{2}|00u\rangle={\bm S}_{\rm rest}^{2}|00u\rangle,
 \qquad {\bm S}_{\rm rest}^{2}\in\{0,2\},
 \qquad P_i|00u\rangle=0,
 \label{eq:annihil}
\end{equation}
because ${\bm S}_{\rm pair}^{2}$ and the cross term $2{\bm S}_{\rm pair}\!\cdot\!{\bm S}_{\rm rest}$ annihilate the state, with ${\bm S}_{\rm pair}={\bm S}_{3\ell}+{\bm S}_{3\ell+1}$.  The values $J(J+1)\in\{0,2\}$ then give $P_i=0$.  Hence $H(1)|00u\rangle=-\tfrac{5L}{16}|00u\rangle$, and the three
translations of $|00u\rangle$ are exact ground states.  Each cell carries
$S^z=\tfrac12$, so they lie in the sector $S^z_{\rm tot}=L/6$.  At $L=6$ the
eigenvector property was verified numerically to $10^{-16}$, and the period-three
pattern has three translates, the multiplet.

  All diagonalizations are performed
in the fixed sector $S^z_{\rm tot}=L/6$, of dimensions 495, 18,564, and
735,471 at $L=12,18,24$.  Let $\det Z$ be the determinant of the projected twist matrix of Sec.~S2 over the three lowest sector states.  Its zero, located by bisection on the sign of $\operatorname{Im}\det Z$, lies at $\theta^{*}=0.6305$ ($L=12$), $0.6357$ ($L=18$), and $0.6376$ ($L=24$), each to better than $10^{-4}$ (Table~\ref{tab:crossing}).  The two pairwise
fits $a+b/L^{2}$ give $a=0.6399$ and $0.6401$, and the three-point fit with
an additional $c/L^{4}$ term gives $0.6401$, whereas fits linear in $1/L$ are
inconsistent between the pairs ($0.646$ and $0.643$).  The corrections are therefore of order $1/L^{2}$ with coefficient $b\simeq-1.4$, the order found for the level crossings of level spectroscopy~\cite{okamotonomura1992}, although at $L=6$, $12$, $18$, and $24$ the gap above the multiplet stays open at the zero (Table~\ref{tab:crossing}) and the determinant passes through zero without a level crossing.  The extrapolated transition is $\theta_c=0.640(1)$, the three fits above spreading by $0.0002$ and the quoted uncertainty allowing for the orders neglected.  On the ring, gap scaling does not locate the transition at these sizes, in agreement with the observation of Hida and Affleck that with periodic boundaries $L\Delta$ is constant near the critical point~\cite{hida2005}.  Let $E_0\le E_1\le E_2\le E_3$ be the lowest sector energies.  The multiplet splitting obeys $L(E_2-E_0)=0.77$ at $\theta=0.60$--$0.65$ for $L=12$, $18$, and $24$ alike, so the scaled gaps of different sizes do not cross.  With the gap to the fourth state, $L(E_3-E_0)=3.0$--$3.4$, the phenomenological-renormalization crossings are not stable ($0.65$ for the pair $12$--$18$ and $0.83$ for $18$--$24$).  Away from the transition the splitting closes faster.  At $\theta=0$ the values are $L(E_2-E_0)=0.51$, $0.15$, and $0.06$ for $L=6$, $12$, and $18$, consistent with the exponential closing of a tunneling splitting~\cite{hida2005}.  At $\theta=0.9$, closer to the transition, they are $L(E_2-E_0)=0.29$, $0.34$, and $0.29$ at these sizes.
The published estimate $\theta_c\simeq0.57$ \cite{hida2005} was obtained
for this Hamiltonian by a different estimator.  Hida and Affleck computed
the lowest gap $\Delta$ in the magnetization sector on open chains of $L$
and $L+6$ sites, located the crossing of the scaled gaps $L\Delta(L)$ and
$(L+6)\Delta(L+6)$, and extrapolated the crossings in $1/(L+3)$.  They chose
open boundaries because on the ring the gap inside the multiplet closes
exponentially in both phases.  On an open chain the boundaries split the multiplet differently in the two phases: a unique lowest state in the $uud$ phase and a pair of states related by inversion in the $00u$ phase, whose splitting closes exponentially.  The crossing therefore locates the point at which a boundary-controlled gap changes character.  The authors state that the finite-size crossings have a large size dependence and that the extrapolated value is not accurate.  The determinant zero used here is defined on the ring, involves no gap, and is the multiplet form of the twist-operator criterion of Nakamura and Todo~\cite{nakamuratodo2002}.  Its finite-size corrections are of order $1/L^{2}$ in the present data.  Three sizes give $\theta_c=0.640(1)$
with the $1/L^{2}$ consistency reported above.  The two estimates differ
because the estimators differ, and the determinant zero is the one with
controlled finite-size behavior.

\emph{Larger sizes.}  Both estimators were extended with the density-matrix renormalization group~\cite{white1992} in its matrix-product-state form~\cite{tenpy}, with bond dimensions of $500$ to $1{,}000$ and energies that reproduce exact diagonalization to $10^{-13}$ at $L=12$, $18$, and $24$.  On periodic rings the three lowest sector states were obtained by successive orthogonalization, the twist was applied site by site, and the determinant was evaluated from the nine overlaps, which reproduces the exact zeros at $L=12$, $18$, and $24$ to $10^{-5}$.  The zero lies at $\theta^{*}=0.63850$, $0.63900$, and $0.63931$ for $L=30$, $36$, and $42$, each bracketed to $10^{-4}$, on the line $0.6400-1.385/L^{2}$ fitted to $L=12$ to $42$, with a root-mean-square residual of $4\times10^{-5}$ (Table~\ref{tab:estimators}).  A fit with a free exponent over $L=12$ to $42$ returns $1.9$ to $2.1$ and $\theta_c=0.6400$ to $0.6402$.  The scaled-gap crossings of Ref.~\cite{hida2005} were computed for open chains of $L$ and $L+6$ sites with the Hamiltonian of Eq.~\eqref{eq:ha} truncated to the chain and the lowest gap in the sector $S^z_{\rm tot}=L/6$.  The pairs $(12,18)$ and $(18,24)$ give $0.7909$ and $0.7292$ by exact diagonalization, which reproduce the first two points of their Fig.~19, and the pairs from $(24,30)$ to $(84,90)$ follow by DMRG (Table~\ref{tab:estimators}).  A straight line in $1/(L+3)$ through the first three pairs gives $0.571$, the published value.  The later pairs leave that line, pass $0.640$ near $63$ sites, and still move by $0.0005$ per pair at $90$ sites.  Fits of different forms, a power law with a free exponent, an exponential tail, and a sum of $1/L$ and $1/L^{2}$ terms, each with residuals below $10^{-4}$, give limits between $0.632$ and $0.638$.  With the limit held at the ring value $0.640$, corrections in $1/L$, $1/L^{2}$, and $1/L^{3}$ fit the pairs from $39$ to $87$ sites with residuals of $2\times10^{-5}$, as small as those of the free fits, so the sequence is consistent with the ring value and has not converged at ninety sites.  The two estimators therefore agree on the transition to $0.005$ at the sizes reached, and the determinant zero is the one whose corrections are small and of a single form (main text, Fig.~7).

\begin{table}[t]
\caption{Zero of $\det Z$ over the three lowest sector states, by bisection,
with the multiplet splitting and the gap to the fourth state at the zero.}
\label{tab:crossing}
\begin{ruledtabular}
\begin{tabular}{cccc}
$L$ & $\theta^{*}(L)$ & $E_2-E_0$ & $E_3-E_2$\\
\hline
6 & 0.6000 & 0.123 & 0.500\\
12 & 0.63046 & 0.064 & 0.207\\
18 & 0.63570 & 0.043 & 0.136\\
24 & 0.63761 & 0.032 & 0.099\\
\end{tabular}
\end{ruledtabular}
\end{table}

\begin{table}[t]
\caption{The two estimators of the transition at larger sizes by DMRG: the zero $\theta^{*}$ of $\det Z$ on rings of $L$ sites, and the crossing $\theta_c(L,L+6)$ of the scaled gaps $L\Delta$ of open chains of $L$ and $L+6$ sites.  The exact values at the smaller sizes are in Table~\ref{tab:crossing} and in the text.}
\label{tab:estimators}
\begin{ruledtabular}
\begin{tabular}{cc@{\hspace{2em}}cc}
$L$ & $\theta^{*}(L)$ & pair & $\theta_c(L,L+6)$\\
\hline
30 & 0.63850 & (24, 30) & 0.6926\\
36 & 0.63900 & (30, 36) & 0.6712\\
42 & 0.63931 & (36, 42) & 0.6584\\
 & & (42, 48) & 0.6504\\
 & & (48, 54) & 0.6453\\
 & & (54, 60) & 0.6420\\
 & & (60, 66) & 0.6397\\
 & & (66, 72) & 0.6381\\
 & & (72, 78) & 0.6370\\
 & & (78, 84) & 0.6362\\
 & & (84, 90) & 0.6357\\
\end{tabular}
\end{ruledtabular}
\end{table}

\begin{figure}[t]
 \includegraphics[width=0.6\textwidth]{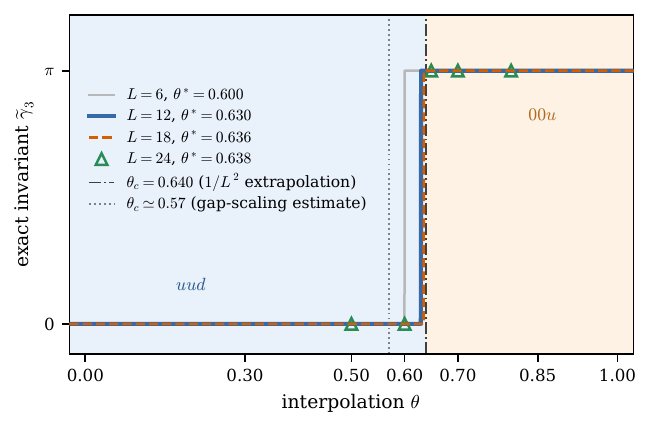}
 \caption{\textbf{Exact invariant and the finite-size zero.}  The exact invariant for $L=6$, $12$, and $18$ with zeros $\theta^{*}=0.600$, $0.630$, and $0.636$, the $L=24$ values at the computed points ($\theta^{*}=0.638$), the $1/L^{2}$ extrapolation $\theta_c=0.640$ (dash-dotted), and the gap-scaling estimate $0.57$ of Ref.~\cite{hida2005} (dotted).}
 \label{fig:theory}
\end{figure}

\section{S2. Selection rule, quantization, and normalization}

This section derives the three statements behind the rank-3 twist invariant (minus the phase of the multiplet twist determinant, main text): the translation identity that fixes the rank, the inversion identity that quantizes the determinant phase, and the reference phase that removes the size- and convention-dependent part of $\gamma_3$.  Writing
\begin{equation}
 \Utw=\exp\!\left[i\frac{2\pi}{L}\sum_jjS_j^z\right],
\end{equation}
translation by one site, $T$, gives
\begin{equation}
 T\Utw T^\dagger
 =-e^{i2\pi S^z_{\rm tot}/L}\Utw\equiv \omega\Utw.
 \label{eq:selection}
\end{equation}
The minus sign is the spin-$1/2$ boundary factor.  If
$T|k_a\rangle=e^{ik_a}|k_a\rangle$, then
\begin{equation}
 (e^{i(k_a-k_b)}-\omega)\langle k_a|\Utw|k_b\rangle=0.
\end{equation}
At $S^z_{\rm tot}=L/6$, $\omega=e^{-i2\pi/3}$, so the three plateau momenta
$0,\pm2\pi/3$ are connected in one directed cycle.  Exact diagonalization confirms that the three lowest states of the sector carry these momenta at each of the seven couplings and at $L=6$, $12$, and $18$.  In the corresponding ordering of the momentum eigenstates, the projected twist matrix $Z_{ab}=\langle k_a|\Utw|k_b\rangle$ and its nonzero entries $z_a$ are
\begin{equation}
 Z=\begin{pmatrix}0&0&z_2\\z_0&0&0\\0&z_1&0\end{pmatrix},
 \qquad \det Z=z_0z_1z_2.
\end{equation}
This form proves, without a thermodynamic limit, that all momentum-diagonal
rank-1 elements and all projected principal $2\times2$ determinants vanish.

For site inversion $I:S_j^z\mapsto S_{-j}^z$, the origin and boundary terms
give
\begin{equation}
 I\Utw I^{-1}=\varphi\Utw^\dagger,
 \qquad \varphi=-e^{2\pi iS^z_{\rm tot}},
\end{equation}
so that $\varphi=-1$ when $S^z_{\rm tot}$ is an integer ($L$ a multiple of
six) and $\varphi=+1$ when it is a half-integer ($L=9,15,\dots$).  If the projector onto the multiplet is inversion invariant, then
\begin{equation}
 \det Z=\varphi^3(\det Z)^*.
 \label{eq:smpinning}
\end{equation}
For $L$ a multiple of six, $\det Z$ is therefore purely imaginary and its phase is pinned to $\pm\pi/2$.  For $L=9$ and $15$, $\det Z$ is purely real and pinned to $0$ or $\pi$.  The normalized invariant defined below is unchanged, $0$ for
$\theta\le0.6$ and $\pi$ for $\theta\ge0.7$ at both sizes, because the reference phase carries the same size- and convention-dependent part.  At these sizes the number of cells $L/3$ is odd and the change of the invariant is forced to proceed by a level crossing.  Under inversion each singlet of the $00u$ state contributes a sign, so the inversion parity of its momentum-zero combination is $(-1)^{L/3}$, against $+1$ for the $uud$ product state.  For odd $L/3$ the parity of the momentum-zero member of the multiplet must change between the two ends of the path, and a parity can change only where the multiplet exchanges a state with its complement.  Accordingly the gap to the fourth state is $0.02$ at $\theta=0.6$ for $L=9$ and $15$, against $0.22$ for $L=12$, and this is why the hardware sizes are $6$, $12$, and $18$.  The jump proceeds as follows.  At $L=9$ and $15$ the inversion parity $\eta_0$ of the momentum-zero state changes from $+1$ to $-1$ between $\theta=0.62$ and $0.64$, at a level crossing inside the $k=0$ sector, the pair entry keeps a modulus of $0.88$ to $0.98$, and the twist expectation value of the odd state keeps its sign, $-0.44$ to $-0.49$ at $L=9$ and $+0.44$ to $+0.49$ at $L=15$.  The determinant changes sign through $\eta_0$, not through a zero of the pair entry as at $L=6$, $12$, and $18$.  The single-state route of the main text reads the invariant with $\eta_0$ fixed, so it is complete at the sizes where $\eta_0$ is the same on both sides of the transition, which are the sizes used.
The construction also requires the ring.  On an open chain at $L=12$ the ground state is unique in both phases (gap $0.11$--$0.17$ to the first excited state).  In the $00u$ phase this gap is the splitting of the two end configurations of Hida and Affleck, a singlet at one end and a polarized spin at the other against its mirror image, which closes exponentially with $L$~\cite{hida2005}, and at twelve sites it is $0.11$.  With the twist centered on the chain, its twist phase is $0$ at each $\theta$, and so is the phase of the determinant over the three lowest states.  The value $\pi$ is a property of the ring, where the multiplet exists and one bond closes the loop.

\emph{The single-state reduction.}  Inversion maps momentum $k$ to $-k$ and leaves the multiplet invariant, so the two states with $k=\pm2\pi/3$ are degenerate and the momentum-zero state is an inversion eigenstate, $I|k_0\rangle=\eta_0|k_0\rangle$ with $\eta_0=\pm1$.  Exact diagonalization gives $\eta_0=+1$ at every coupling of this work and at $L=6$, $12$, and $18$.  At $L=9$ and $15$ it is $+1$ for $\theta\le0.62$ and $-1$ for $\theta\ge0.64$, as stated above.  The product-state multiplet of the reference phase also has $\eta_0=+1$, because its momentum-zero state is the symmetric sum of the three translations.  With $I|k_1\rangle=e^{i\chi}|k_2\rangle$ the even and odd combinations of the pair are $|e\rangle$ and $|o\rangle$ of the main text, and the twist entries obey $z_0=\eta_0\varphi e^{-i\chi}z_2^{*}$ and $e^{-i\chi}z_1=\varphi(e^{-i\chi}z_1)^{*}$.  Hence $\langle e|\Utw|e\rangle=-\langle o|\Utw|o\rangle=\tfrac12e^{-i\chi}z_1$ and $\det Z=2\eta_0|z_2|^{2}\langle o|\Utw|o\rangle$ for $\varphi=-1$, so the invariant is the twist phase of the odd state, and the twist phase of the even state shifted by $\pi$.  The determinant of the even subspace spanned by $|k_0\rangle$ and $|e\rangle$ is $-\langle k_0|\Utw|e\rangle\langle e|\Utw|k_0\rangle=-\tfrac12\eta_0\varphi|z_2|^{2}=\tfrac12|z_2|^{2}$, real and positive.  Table~\ref{tab:oddentries} lists the exact entries.  The two entries that touch the momentum-zero state, $|z_0|=|z_2|$, stay between $0.84$ and $0.96$ on both sides of the transition.  The pair entry $|z_1|$ passes through zero at the finite-size zero of the determinant, so the jump of the invariant is the sign change of one entry.  Within the pair the identities of this paragraph were verified numerically at every listed point, and the magnitude identity $|\det Z|=2|z_2|^{2}|\langle o|\Utw|o\rangle|$ holds to $10^{-4}$.

The degenerate pair that carries the reduction exists for odd rank only.  Let a period-$N$ multiplet carry the momenta $2\pi j/N$, $j=0,\dots,N-1$, and let the twist shift the momentum by $q=2\pi r/N$ with $\gcd(r,N)=1$.  A degenerate pair $|{\pm}k\rangle$ whose members the twist connects requires $2k\equiv-q\pmod{2\pi}$, that is $4\pi j/N\equiv-2\pi r/N$, or $2j\equiv-r\pmod N$.  For odd $N$ the number $2$ is invertible modulo $N$ and the congruence has a solution.  For even $N$ the left side is even and $r$ is odd, so it has none.  The rank-2 companion~\cite{paper0} has $N=2$: its momenta $0$ and $\pi$ are nondegenerate and have vanishing twist expectation, so it has no such pair.  Any superposition of its two states carries the invariant modulo $\pi$: inversion relates the two off-diagonal entries by complex conjugation up to a sign, so the twist expectation value of every state of the doublet lies on one axis of the complex plane, and the invariant fixes which axis.  At rank 4 the mirror pairs are two momentum steps apart, so the reduction of this section is not available there.  The rank-3 multiplet of this work has the pair.

\begin{table}[t]
\caption{Exact twist entries of the multiplet in the ordering of the main text, $z_0=\langle k_1|\Utw|k_0\rangle$, $z_1=\langle k_2|\Utw|k_1\rangle$, $z_2=\langle k_0|\Utw|k_2\rangle$, with $|z_0|=|z_2|$ by inversion.  ``Even det'' is the phase of the determinant of the even subspace spanned by $|k_0\rangle$ and $|e\rangle$.  At $L=6$, $\theta=0.60$ is the finite-size zero itself, where $z_1=0$ and the invariant is undefined.}
\label{tab:oddentries}
\begin{ruledtabular}
\begin{tabular}{ccccccc}
$L$ & $\theta$ & $|z_0|=|z_2|$ & $|z_1|$ & $\arg\langle o|\Utw|o\rangle$ & even det & $\gamma_3$\\
\hline
6 & 0.00 & 0.838 & 0.316 & $+\pi/2$ & $0$ & $-\pi/2$\\
6 & 0.59 & 0.919 & 0.008 & $+\pi/2$ & $0$ & $-\pi/2$\\
6 & 0.60 & 0.920 & 0.000 & undefined & $0$ & undefined\\
6 & 0.61 & 0.922 & 0.008 & $-\pi/2$ & $0$ & $+\pi/2$\\
6 & 1.00 & 0.943 & 0.333 & $-\pi/2$ & $0$ & $+\pi/2$\\
12 & 0.00 & 0.860 & 0.757 & $-\pi/2$ & $0$ & $+\pi/2$\\
12 & 0.630 & 0.9645 & 0.0011 & $-\pi/2$ & $0$ & $+\pi/2$\\
12 & 0.631 & 0.9646 & 0.0013 & $+\pi/2$ & $0$ & $-\pi/2$\\
12 & 1.00 & 0.909 & 0.795 & $+\pi/2$ & $0$ & $-\pi/2$\\
\end{tabular}
\end{ruledtabular}
\end{table}

\emph{Reference phase.}  For $L$ a multiple of six, Eq.~\eqref{eq:smpinning}
fixes $\gamma_3=-\arg\det Z$ to $+\pi/2$ or $-\pi/2$.  Which of the two occurs depends on $L$, and it would reverse under a shift of all site labels in $\Utw$ by one.  With the labels $1,\dots,L$ in place of $0,\dots,L-1$,
\begin{equation}
 \Utw\to e^{i2\pi S^z_{\rm tot}/L}\,\Utw,\qquad
 \det Z\to e^{i6\pi S^z_{\rm tot}/L}\det Z=-\det Z\qquad(S^z_{\rm tot}=L/6).
 \label{eq:labelshift}
\end{equation}
Which site is called site $0$ does not matter.  Moving the origin by one site, with the labels taken modulo $L$, gives
\begin{equation}
 \Utw\to-e^{-i2\pi S^z_{\rm tot}/L}\,\Utw,\qquad
 \det Z\to\big(-e^{-i2\pi S^z_{\rm tot}/L}\big)^{3}\det Z=\det Z\qquad(S^z_{\rm tot}=L/6).
 \label{eq:originshift}
\end{equation}  Neither dependence distinguishes the two plateau phases.  Both are removed by subtracting the value that the same
determinant, at the same $L$ and with the same labels, takes for the product-state pattern of the $uud$ phase. This value is the reference phase $\gamma_{\rm ref}(L)$ of the main text, and it is computed here in closed form. The pattern is the product state $|uud\rangle_0$ with $S^z_j=s_j$, where $s_j=+\tfrac12,+\tfrac12,-\tfrac12$ repeats from site $0$.  Its translations are $|uud\rangle_m=T^{m}|uud\rangle_0$ with $m=0,1,2$.  The three states are orthonormal because they are distinct product states.  They span a three-state multiplet with the momenta $0$ and $\pm2\pi/3$, the product-state counterpart of the plateau multiplet.  Since
$\Utw$ is a function of the operators $S^z_j$ and
$S^z_j|uud\rangle_0=s_j|uud\rangle_0$ for each site $j$,
\begin{equation}
 \Utw|uud\rangle_0=\exp\Big[i\frac{2\pi}{L}\sum_{j=0}^{L-1}j\,s_j\Big]|uud\rangle_0
 =e^{i\vartheta_0}|uud\rangle_0 .
 \label{eq:reftheta0}
\end{equation}
The sum is evaluated by grouping the sites in blocks of three: the sites
$3b$, $3b+1$, and $3b+2$ carry $+\tfrac12$, $+\tfrac12$, and $-\tfrac12$,
with $b=0,\dots,L/3-1$, so
\begin{align}
 \sum_{j=0}^{L-1}j\,s_j&=\frac12\sum_{b=0}^{L/3-1}\big[3b+(3b+1)-(3b+2)\big]
 \label{eq:refsum1}\\
 &=\frac12\sum_{b=0}^{L/3-1}(3b-1)
 \label{eq:refsum2}\\
 &=\frac{L(L-5)}{12},
 \label{eq:refsum3}
\end{align}
where Eq.~\eqref{eq:refsum3} uses $\sum_{b=0}^{n-1}b=n(n-1)/2$ with
$n=L/3$, and therefore
\begin{equation}
 \vartheta_0=\frac{2\pi}{L}\,\frac{L(L-5)}{12}=\frac{\pi(L-5)}{6}.
 \label{eq:refthetavalue}
\end{equation}
The translations are eigenstates as well: Eq.~\eqref{eq:selection} in the form $\Utw T=\omega^{-1}T\Utw$, applied $m$ times, gives
\begin{align}
 \Utw|uud\rangle_m&=\Utw T^{m}|uud\rangle_0=\omega^{-m}T^{m}\Utw|uud\rangle_0
 \label{eq:refthetam1}\\
 &=\omega^{-m}e^{i\vartheta_0}T^{m}|uud\rangle_0=\omega^{-m}e^{i\vartheta_0}|uud\rangle_m.
 \label{eq:refthetam}
\end{align}
In the basis of the three translations the projected twist matrix is
therefore diagonal, and the determinant of a diagonal matrix is the
product of its entries:
\begin{gather}
 (Z_{\rm ref})_{mn}=\langle uud_m|\Utw|uud_n\rangle=\omega^{-n}e^{i\vartheta_0}\,\delta_{mn},
 \label{eq:refzcl}\\
 \det Z_{\rm ref}=e^{3i\vartheta_0}\,\omega^{-3}=e^{3i\vartheta_0},
 \label{eq:refdetcl}\\
 \gamma_{\rm ref}(L)=-\arg\det Z_{\rm ref}=-3\vartheta_0
 =-\frac{\pi(L-5)}{2}\pmod{2\pi},
 \label{eq:refgcl}
\end{gather}
where $\omega^{-3}=1$ because $\omega=e^{-i2\pi/3}$ at $S^z_{\rm tot}=L/6$.  The
reference phase is $-\pi/2$ at $L=6$ and $18$, $+\pi/2$ at $L=12$, $0$ at
$L=9$, and $\pi$ at $L=15$.  Subtracting it removes the size dependence
and leaves the $0$-or-$\pi$ invariant of the main text, which is $0$ for the product-state multiplet by construction.  The $00u$ state could serve equally as the reference, which would exchange the two values.  It is not an eigenstate of $\Utw$, because the twist rotates each singlet pair partly into a triplet, so its determinant is not a product of eigenvalues.  The
statements of this paragraph were verified by exact diagonalization at
$L=6$ and $12$: the value of $\vartheta_0$, the phases
$\vartheta_0+2\pi m/3$ of the translations, the reference phase, the
independence of $\det Z$ from the choice of site $0$, the sign reversal under the shift of site labels, and the value $\pi$ for the three translations of
$00u$, which span the ground space at $\theta=1$.

\section{S3. Loader training and checks}

The loader at $L=12$ and $18$ is one parametrized circuit per coupling, shared by the three period-three product inputs $|r_c\rangle$.  In those inputs $|r_1\rangle$ has the spin down on the sites $j\equiv0$, $|r_2\rangle$ on $j\equiv2$, and $|r_0\rangle$ on $j\equiv1\pmod3$.  Site $0$ is therefore down in $|r_1\rangle$ only and site $1$ in $|r_0\rangle$ only.  The loader's family is the block family of the rank-2 companion~\cite{paper0}.  Each of six repetitions applies the two-qubit block
\begin{equation}
 G_{ij}(\alpha,\beta)=\exp[-i\alpha(X_iX_j+Y_iY_j)/2]\,\exp[-i\beta Z_iZ_j/4],
 \label{eq:S3block}
\end{equation}
to every even bond and then to every odd bond, the periodic bond included.  The block is an exchange of angle $\alpha$ followed by an Ising rotation of angle $\beta$.  One $R_z$ rotation per site closes the repetition.  Each repetition has $3L$ parameters, 216 in all at $L=12$ and 324 at $L=18$.  Every gate conserves the total $S^z$.  The Ising angles make the family interacting.  Without them the outputs are free-fermion states.

\emph{Objective.}  The parameters minimize the subspace energy of the three outputs with a symmetry term,
\begin{equation}
 C_\lambda=\sum_{c=0}^{2}\langle r_c|U^{\dagger}H(\theta)U|r_c\rangle
 +\lambda\sum_{S\in\{T,I_b\}}\sum_{c=0}^{2}\big\|(1-\Pi)\,S\,U|r_c\rangle\big\|^{2},
 \qquad\lambda=\tfrac12,
 \label{eq:S3cost}
\end{equation}
with $\Pi=FF^{\dagger}$ the projector onto the span of the three outputs, $F=(U|r_0\rangle,U|r_1\rangle,U|r_2\rangle)$ the output basis, $T$ the translation by one site, and $I_b$ the reflection about the bond between sites $0$ and $1$, $S^z_j\mapsto S^z_{1-j}$, the product of the site inversion and the translation by one site, which is the mirror used in the training and in the odd state of the main text.  The symmetry term is the weight of the symmetry images of the three outputs that falls outside their span.  Because the outputs are orthonormal, it equals $3-\sum_{a,b}|\langle r_a|U^{\dagger}SU|r_b\rangle|^{2}$ for each symmetry, the form evaluated in the training.  It is zero for any invariant three-dimensional subspace, the exact multiplet included, and positive otherwise.  It is evaluated from the loader outputs and the two site permutations and uses no eigenvector.  The gradient of both terms is computed by the adjoint method.  The parameters are optimized by L-BFGS from four starting points per size and coupling: the lowest-energy parameters of an energy-only search, the parameters of that search whose eigenvector matrix $R$ is closest to unitary, and two random starts.  The parameters of lowest $C_\lambda$ are selected.  The selection uses no eigenvector, twist value, or invariant.

\emph{Why the symmetry term.}  With the energy alone the search at $L=18$ near the transition does not resolve the multiplet.  Its lowest-energy parameters lie two to three gaps above the exact multiplet energy, and their output basis has a multiplet weight of $0.39$, $0.17$, and $0.05$ at $\theta=0.5$, $0.6$, and $0.7$.  The symmetry term raises the three weights to $0.67$, $0.56$, and $0.60$ at the same depth, leaves the invariant values within $0.01\pi$ of the exact ones, and removes a systematic error of $0.12\pi$ in the cycle phase of the output basis at $L=12$, $\theta=0.6$.  A direct maximization of the multiplet weight with the exact projector from the same starting points reaches $0.48$--$0.92$ at $L=18$ and $0.75$--$0.96$ at $L=12$, so the depth and not the objective limits the weight.

\emph{Output basis, pair, and odd state.}  With the parameters fixed, the output basis and its translation are evaluated exactly from the gates, and the odd state and its input follow,
\begin{gather}
 F=(U|r_0\rangle,U|r_1\rangle,U|r_2\rangle),\qquad T_F=F^{\dagger}TF=R\,\mathrm{diag}(\tau_0,\tau_1,\tau_2)R^{-1},\qquad k_c=\arg\tau_c,\qquad P=FR,
 \label{eq:S3frame}\\
 W_\pm=P_\pm^{\dagger}I_bP_\pm,\qquad \tfrac12(W_\pm+W_\pm^{\dagger})\,u=w_{\min}u,\qquad |o_F\rangle=P_\pm u/\|P_\pm u\|,\qquad \kappa=R_\pm u/\|R_\pm u\|,
 \label{eq:S3odd}\\
 |o_F\rangle=U\sum_{c=0}^{2}\kappa_c|r_c\rangle,\qquad
 |\chi_o\rangle=\frac{|r_a\rangle+e^{i\phi}|r_b\rangle}{\sqrt2},\qquad \phi=\arg\frac{\kappa_b}{\kappa_a},
 \label{eq:S3input}
\end{gather}
where $P_\pm$ holds the two columns of $P$ with $k=\pm2\pi/3$, $R_\pm$ the two columns of $R$ that belong to them, $u$ the eigenvector of lowest eigenvalue $w_{\min}$, and $a$, $b$ the two coefficients of largest magnitude.  For a trained span $T_F$ is a contraction and not a unitary, and $|\tau_c|$ approaches one as the span approaches the multiplet.  For the exact multiplet $w_{\min}=-1$.  For the trained bases the two columns of $P_\pm$ are not orthogonal, so for unit $u$ the reflection expectation value of the normalized odd state is $\langle o_F|I_b|o_F\rangle=w_{\min}/\|P_\pm u\|^{2}$, and it lies within $0.045$ of $-1$ (Tables~\ref{tab:loader12} and \ref{tab:loader18}).  For every submitted loader the third coefficient has a magnitude below $0.01$, and Table~\ref{tab:patterns} lists the two patterns, the phase, and the dropped weight $|\kappa_{\rm other}|^{2}$.

\emph{Checks.}  Tables~\ref{tab:loader12} and \ref{tab:loader18} list seven checks for each submitted loader.  They are the smallest weight of the three outputs' span on the exact multiplet, the energy of the three outputs above the sum of the three lowest exact energies, the gap between the multiplet and the fourth state, the symmetry leakage of Eq.~\eqref{eq:S3cost}, the weight of $|o_F\rangle$ on the exact odd state under $I_b$, its defect under the bond reflection, $|\langle o_F|I_b|o_F\rangle+1|$, and the invariant of the odd state of the output basis, $-\arg\langle o_F|\Utw|o_F\rangle-\gamma_{\rm ref}(L)+2\pi/3$ modulo $2\pi$, the form in which the main text reports the single-state route, against the exact invariant.  Table~\ref{tab:patterns} adds the magnitude and the invariant of the executed two-pattern circuit and the native two-qubit gate count of each submitted circuit.  The circuit's invariant differs from that of the three-coefficient odd state by at most $0.006\pi$, and from the exact invariant by at most $0.013\pi$ at $L=12$ and $0.006\pi$ at $L=18$.  These quantities are exact computations on the submitted circuits, not measurements on the processor.

\begin{table}[t]
\caption{Checks of the seven $L=12$ loaders, computed after training: the multiplet weight (the smallest weight of the three-output span on the exact multiplet), the energy excess of the three outputs over the exact multiplet energy, the gap $E_3-E_2$ to the fourth state, the symmetry leakage of Eq.~\eqref{eq:S3cost}, the weight of the odd state of the output basis on the exact odd state under $I_b$, its defect under the bond reflection, and the invariant of the odd state of the output basis against the exact invariant (units of $\pi$).}
\label{tab:loader12}
\begin{ruledtabular}
\begin{tabular}{ccccccccc}
$\theta$ & weight & excess & gap & leakage & odd weight & defect & invariant & exact\\
\hline
0.00 & 0.900 & 0.244 & 0.284 & 0.193 & 0.940 & 0.006 & +0.003 & 0\\
0.30 & 0.884 & 0.259 & 0.256 & 0.329 & 0.888 & 0.024 & -0.004 & 0\\
0.50 & 0.773 & 0.326 & 0.233 & 0.341 & 0.809 & 0.018 & -0.002 & 0\\
0.60 & 0.687 & 0.375 & 0.215 & 0.359 & 0.731 & 0.017 & -0.002 & 0\\
0.70 & 0.725 & 0.283 & 0.191 & 0.314 & 0.774 & 0.035 & +0.988 & 1\\
0.85 & 0.879 & 0.161 & 0.169 & 0.209 & 0.907 & 0.015 & +0.997 & 1\\
1.00 & 0.954 & 0.097 & 0.154 & 0.219 & 0.969 & 0.021 & +0.991 & 1\\
\end{tabular}
\end{ruledtabular}
\end{table}

\begin{table}[t]
\caption{Checks of the seven $L=18$ loaders, as in Table~\ref{tab:loader12}.}
\label{tab:loader18}
\begin{ruledtabular}
\begin{tabular}{ccccccccc}
$\theta$ & weight & excess & gap & leakage & odd weight & defect & invariant & exact\\
\hline
0.00 & 0.903 & 0.328 & 0.238 & 0.323 & 0.932 & 0.027 & +0.003 & 0\\
0.30 & 0.788 & 0.406 & 0.176 & 0.365 & 0.854 & 0.034 & +0.002 & 0\\
0.50 & 0.674 & 0.545 & 0.146 & 0.400 & 0.703 & 0.041 & +0.003 & 0\\
0.60 & 0.561 & 0.647 & 0.138 & 0.452 & 0.584 & 0.045 & +0.001 & 0\\
0.70 & 0.601 & 0.555 & 0.134 & 0.406 & 0.614 & 0.030 & -0.999 & 1\\
0.85 & 0.750 & 0.330 & 0.136 & 0.305 & 0.831 & 0.022 & -0.999 & 1\\
1.00 & 0.904 & 0.221 & 0.126 & 0.411 & 0.922 & 0.030 & +0.999 & 1\\
\end{tabular}
\end{ruledtabular}
\end{table}

\begin{table*}[t]
\caption{The executed single-state inputs and circuits.  For each size and coupling: the two product patterns of the input, the relative phase $\phi$, the dropped weight of the third coefficient, the magnitude $|w_o|$ and the invariant of the submitted circuit in exact arithmetic against the exact invariant (units of $\pi$), and the native two-qubit gates of the real-part circuit as executed on set A (the imaginary-part circuit has the same count).}
\label{tab:patterns}
\begin{ruledtabular}
\begin{tabular}{ccccccccc}
$L$ & $\theta$ & patterns & $\phi/\pi$ & dropped weight & $|w_o|$ & invariant & exact & two-qubit gates\\
\hline
12 & 0.00 & $|r_0\rangle$, $|r_1\rangle$ & +0.430 & $2.9\times10^{-6}$ & 0.422 & -0.003 & 0 & 259\\
12 & 0.30 & $|r_1\rangle$, $|r_0\rangle$ & -0.053 & $7.8\times10^{-6}$ & 0.423 & -0.001 & 0 & 259\\
12 & 0.50 & $|r_1\rangle$, $|r_0\rangle$ & -0.427 & $9.2\times10^{-6}$ & 0.415 & +0.003 & 0 & 259\\
12 & 0.60 & $|r_1\rangle$, $|r_0\rangle$ & -0.430 & $1.8\times10^{-5}$ & 0.413 & +0.003 & 0 & 259\\
12 & 0.70 & $|r_1\rangle$, $|r_0\rangle$ & +0.566 & $1.2\times10^{-5}$ & 0.404 & +0.988 & 1 & 259\\
12 & 0.85 & $|r_0\rangle$, $|r_1\rangle$ & -0.395 & $4.9\times10^{-5}$ & 0.414 & +0.997 & 1 & 259\\
12 & 1.00 & $|r_1\rangle$, $|r_0\rangle$ & +0.730 & $3.3\times10^{-5}$ & 0.419 & +0.989 & 1 & 259\\
18 & 0.00 & $|r_0\rangle$, $|r_1\rangle$ & +0.920 & $2.0\times10^{-7}$ & 0.437 & +0.002 & 0 & 494\\
18 & 0.30 & $|r_0\rangle$, $|r_1\rangle$ & -0.535 & $5.3\times10^{-7}$ & 0.436 & +0.002 & 0 & 494\\
18 & 0.50 & $|r_0\rangle$, $|r_1\rangle$ & +0.152 & $3.1\times10^{-7}$ & 0.436 & +0.002 & 0 & 494\\
18 & 0.60 & $|r_0\rangle$, $|r_1\rangle$ & -0.322 & $1.3\times10^{-6}$ & 0.433 & -0.001 & 0 & 494\\
18 & 0.70 & $|r_2\rangle$, $|r_0\rangle$ & -0.985 & $5.2\times10^{-8}$ & 0.436 & -1.000 & 1 & 490\\
18 & 0.85 & $|r_2\rangle$, $|r_0\rangle$ & +0.555 & $1.3\times10^{-7}$ & 0.442 & +0.995 & 1 & 490\\
18 & 1.00 & $|r_0\rangle$, $|r_2\rangle$ & -0.462 & $6.6\times10^{-7}$ & 0.448 & -0.998 & 1 & 490\\
\end{tabular}
\end{ruledtabular}
\end{table*}

\section{S4. Controlled twist, interference readout, and the two-pattern input}

For the computational bit of site $q$, the twist has phase $\phi_q=-2\pi q/L$ together with a state-independent offset $\Phi_0=\pi(L-1)/2$.  Its
controlled implementation is
\begin{equation}
 \operatorname{ctrl}\!\left(\Utw\right)
 =P_{\rm anc}(\Phi_0)\prod_{q=1}^{L-1}\operatorname{CP}_{{\rm anc},q}(\phi_q).
\end{equation}
Here $P_{\rm anc}$ is the phase gate on the ancilla and $\operatorname{CP}_{{\rm anc},q}$ the controlled-phase gate between the ancilla and site $q$.  The global phase is observable in a Hadamard test and is retained.  The real and imaginary parts of an overlap are read from the ancilla as in the rank-2 companion experiment (the $J_1$--$J_2$ chain at zero field)~\cite{paper0}: the closing Hadamard gives the real part, and one $S^\dagger$ before it gives the imaginary part.  Because the twist is diagonal, a twist expectation value could also be estimated from samples of the data register in the computational basis~\cite{ssh2025}.  The measurements of this work read the phase from the ancilla interference.

\emph{Two-pattern input.}  Let $A$ and $B$ be the sets of sites on which $|r_a\rangle$ and $|r_b\rangle$ have the spin down, and let $D=A\,\triangle\,B=\{d_1<d_2<\cdots\}$ be the sites on which they differ.  The sites down in both, $A\cap B$, form an empty set for every pair used.  The circuit is as follows.
\begin{enumerate}
 \item $X$ on every site of $A\cap B$.
 \item $H$ on $d_1$, then $P(\pm\phi)$ on $d_1$, with the sign such that the $|r_b\rangle$ component carries $e^{i\phi}$ relative to the $|r_a\rangle$ component.
 \item For $i=1,2,\dots$, a controlled-NOT from $d_i$ to $d_{i+1}$ if the two sites are adjacent.  Otherwise $d_{i+1}=d_i+2$ and the site $d_i+1$ is up in both patterns, and the three controlled-NOT gates $d_i\to d_i+1$, $d_i+1\to d_{i+1}$, and $d_i\to d_i+1$ copy the bit through that site and restore it.  Then $X$ on $d_{i+1}$ if the bits of the two patterns at $d_{i+1}$ are opposite to their bits at $d_i$.
\end{enumerate}
Each gate acts on the two components separately. After step 3 the component in which $d_1$ is down carries on every site of $D$ the pattern that is down at $d_1$, and the other component carries the other pattern,
\begin{equation}
 \frac{|0\rangle_{d_1}+e^{\pm i\phi}|1\rangle_{d_1}}{\sqrt2}\otimes|0\cdots0\rangle\;\to\;\frac{|r_a\rangle+e^{i\phi}|r_b\rangle}{\sqrt2},
 \label{eq:S4ladder}
\end{equation}
with no approximation.  The chain uses thirteen controlled-NOT gates at $L=12$ and twenty-one at $L=18$, all between nearest neighbors on the ring.  The whole circuit (input, loader, and controlled twist) reproduces the twist expectation value of the two-pattern state of Eq.~\eqref{eq:S4ladder} after the loader, in exact arithmetic to $6\times10^{-16}$ at $L=12$ and $2\times10^{-15}$ at $L=18$.

\section{S5. Nine-entry measurements at $L=6$}

\emph{Loaders and circuits.}  The loader at $L=6$ is the block family of Sec.~S3 with six repetitions, 108 parameters, trained on Eq.~\eqref{eq:S3cost} at the seven couplings of the sweep.  At this size the family reaches the exact multiplet: the multiplet weight is $1.000$ and the symmetry leakage below $10^{-6}$ at every coupling, so the output basis of Sec.~S3 is the momentum basis to numerical precision, the six forbidden entries of its twist matrix are below $5\times10^{-8}$ at every coupling, and the pair entry at $\theta=0.6$ is $1.1\times10^{-7}$.  The entry circuits are those of the main text on nine qubits: the two-qubit index register $m$ next to the ancilla, the weight gates $U_a$ and the controlled $U_{ab}$ built from the columns of $R$, the fan-out of the register onto the ring, the erase step through the distinguishing sites, the shared loader, and the controlled twist.  Each of the eighteen circuits per coupling reproduces the output-basis entry in exact arithmetic to $6\times10^{-13}$.  Compiled to an all-to-all $\{CZ,\sqrt X,R_z,X\}$ basis at optimization level 3, the four sections of an entry circuit cost
\begin{equation}
 \text{register (ancilla Hadamard, }U_a,\ \text{controlled }U_{ab}\text{)}:\ 10,\qquad
 \text{patterns and erase}:\ 10,\qquad
 \text{loader}:\ 108,\qquad
 \text{twist}:\ 9,
 \label{eq:S5cost}
\end{equation}
native two-qubit gates, 137 in all.  The gate $U_a$ by itself costs two.  The controlled part of the circuit is the register section and the twist, 19 gates against 108 for the loader.  After routing to ibm\_fez the circuits have 228 to 247 native two-qubit gates.  The momentum labels are taken in the order of increasing eigenvalue phase of $T_F$, $k=0$, $2\pi/3$, $4\pi/3\equiv-2\pi/3$.  The exact support is then the directed cycle $\mathcal C=\{(0,1),(1,2),(2,0)\}$, and the estimator is the cycle phase of the main text,
\begin{equation}
 \gamma_3^{\rm cyc}=-\arg\!\left[Z_{01}Z_{12}Z_{20}\right].
 \label{eq:cycleSM}
\end{equation}
The pair entry $Z_{12}$ is the one that vanishes at the finite-size zero.

\emph{Shots and settings.}  Each coupling was measured on two sets of physical qubits, A and B, chosen before the run from the calibration data of the day and shared by the seven couplings.  The pair entry is the cycle entry of smallest exact magnitude.  Its two circuits received 30,000 shots each, and 60,000 at $\theta=0.5$ and $0.7$, where the exact entry is $0.07$ to $0.08$.  The other sixteen circuits received 6,000 shots each.  Randomized compilation, measurement twirling, and dynamical decoupling were as in Sec.~S6.  The estimators and the bootstrap are those of Sec.~S6, with the index register required to read $00$ for the sector-selected value.

\emph{Results.}  Tables~\ref{tab:l6full} and \ref{tab:l6entries} list the values.  At the six couplings where the invariant is defined, the cycle phase from all shots lies on the predicted side of zero on both sets, and the jump between $\theta=0.5$ and $0.7$ is resolved on both.  On set B it lies within $0.067\pi$ of the exact value at every coupling, with bootstrap widths of $0.026$--$0.085\pi$.  On set A it lies within $0.053\pi$ at $\theta=0$, $0.5$, $0.7$, and $1.0$.  At $0.3$ and $0.85$ it deviates by $0.178\pi$ and $0.141\pi$, about three times its widths of $0.054$ and $0.056\pi$ there.  Sector selection moves the set-A value at $0.85$ to within $0.043\pi$ of the exact value and leaves the one at $0.3$ at $0.168\pi$, a systematic rotation of the weak entry on that set of qubits.  The two sets agree within $0.07\pi$ at four couplings and differ by $0.11\pi$ at $0.85$ and $0.17\pi$ at $0.3$.  At $\theta=0.6$, the finite-size zero of this size, the measured pair entry is $0.006$ and $0.007$ on the two sets.  The same entry is $0.016$ to $0.031$ at $\theta=0.5$ and $0.7$ and $0.039$ to $0.109$ at the four outer couplings, so the entry that carries the jump is smallest at the finite-size zero in the all-shot values, at the level of shot noise.  The two entries that touch the momentum-zero state are $0.16$ to $0.30$ in magnitude against exact values of $0.84$ to $0.94$, $19$--$31\%$ retained.  Per in-sector shot (Sec.~S6), with $29$ to $40\%$ of the shots in the sector, they are $0.38$ to $0.59$, the pair entry is $0.09$ to $0.22$ at the four outer couplings and $0.02$ at the zero, and the forbidden entries are at most $0.09$.  The six forbidden entries are at most $0.046$ in magnitude at every coupling and set.

\begin{table*}[t]
\caption{Nine-entry measurements at $L=6$ on ibm\_fez.  For each coupling and set of physical qubits: the exact cycle phase of the submitted circuits and the cycle phase from all shots with its bootstrap standard deviation, the invariant $\widetilde\gamma_3=\gamma_3^{\rm cyc}-\gamma_{\rm ref}(6)$ read against $0$ and $1$ (units of $\pi$), the exact and the measured magnitude of the pair entry $Z_{12}$, and the largest magnitude among the six forbidden entries.  At $\theta=0.6$ the pair entry vanishes and the phase has no value.}
\label{tab:l6full}
\begin{ruledtabular}
\begin{tabular}{ccccccccc}
$\theta$ & set & exact phase & phase & $\sigma$ & invariant & exact $|Z_{12}|$ & $|Z_{12}|$ & forbidden\\
\hline
0.00 & A & -0.500 & -0.505 & 0.041 & -0.005 & 0.316 & 0.083 & 0.046\\
0.00 & B & -0.500 & -0.536 & 0.030 & -0.036 & 0.316 & 0.094 & 0.019\\
0.30 & A & -0.500 & -0.678 & 0.054 & -0.178 & 0.192 & 0.045 & 0.044\\
0.30 & B & -0.500 & -0.510 & 0.044 & -0.010 & 0.192 & 0.049 & 0.023\\
0.50 & A & -0.500 & -0.499 & 0.067 & +0.001 & 0.073 & 0.020 & 0.034\\
0.50 & B & -0.500 & -0.433 & 0.085 & +0.067 & 0.073 & 0.016 & 0.029\\
0.60 & A & -- & -- & -- & -- & 0.000 & 0.006 & 0.042\\
0.60 & B & -- & -- & -- & -- & 0.000 & 0.007 & 0.029\\
0.70 & A & +0.500 & +0.547 & 0.052 & -0.953 & 0.081 & 0.031 & 0.038\\
0.70 & B & +0.500 & +0.530 & 0.068 & -0.970 & 0.081 & 0.020 & 0.030\\
0.85 & A & +0.500 & +0.359 & 0.056 & +0.859 & 0.211 & 0.039 & 0.035\\
0.85 & B & +0.500 & +0.472 & 0.045 & +0.972 & 0.211 & 0.048 & 0.037\\
1.00 & A & +0.500 & +0.447 & 0.032 & +0.947 & 0.333 & 0.090 & 0.030\\
1.00 & B & +0.500 & +0.482 & 0.026 & +0.982 & 0.333 & 0.109 & 0.025\\
\end{tabular}
\end{ruledtabular}
\end{table*}

\begin{table*}[t]
\caption{The nine measured magnitudes $|Z_{ab}|$ at $L=6$ from all shots, for each coupling and set of Table~\ref{tab:l6full}, in the row-major order $(a,b)=(0,0),(0,1),\dots,(2,2)$ of the momentum labels $k=0,2\pi/3,4\pi/3\equiv-2\pi/3$.  The three cycle entries are $(0,1)$, $(1,2)$, and $(2,0)$.}
\label{tab:l6entries}
\begin{ruledtabular}
\begin{tabular}{ccccccccccc}
$\theta$ & set & $(0,0)$ & $(0,1)$ & $(0,2)$ & $(1,0)$ & $(1,1)$ & $(1,2)$ & $(2,0)$ & $(2,1)$ & $(2,2)$\\
\hline
0.00 & A & 0.024 & 0.190 & 0.028 & 0.046 & 0.009 & 0.083 & 0.159 & 0.023 & 0.009\\
0.00 & B & 0.005 & 0.250 & 0.009 & 0.010 & 0.019 & 0.094 & 0.249 & 0.013 & 0.008\\
0.30 & A & 0.039 & 0.173 & 0.031 & 0.023 & 0.044 & 0.045 & 0.175 & 0.008 & 0.011\\
0.30 & B & 0.015 & 0.240 & 0.009 & 0.023 & 0.017 & 0.049 & 0.250 & 0.016 & 0.021\\
0.50 & A & 0.013 & 0.217 & 0.034 & 0.029 & 0.029 & 0.020 & 0.228 & 0.009 & 0.029\\
0.50 & B & 0.016 & 0.258 & 0.021 & 0.029 & 0.010 & 0.016 & 0.253 & 0.019 & 0.015\\
0.60 & A & 0.021 & 0.202 & 0.018 & 0.016 & 0.020 & 0.006 & 0.209 & 0.042 & 0.010\\
0.60 & B & 0.006 & 0.248 & 0.022 & 0.022 & 0.029 & 0.007 & 0.245 & 0.020 & 0.019\\
0.70 & A & 0.018 & 0.204 & 0.016 & 0.017 & 0.024 & 0.031 & 0.180 & 0.038 & 0.012\\
0.70 & B & 0.030 & 0.282 & 0.021 & 0.027 & 0.016 & 0.020 & 0.278 & 0.029 & 0.012\\
0.85 & A & 0.005 & 0.204 & 0.021 & 0.021 & 0.024 & 0.039 & 0.220 & 0.016 & 0.035\\
0.85 & B & 0.016 & 0.277 & 0.026 & 0.003 & 0.016 & 0.048 & 0.270 & 0.011 & 0.037\\
1.00 & A & 0.013 & 0.234 & 0.029 & 0.017 & 0.016 & 0.090 & 0.224 & 0.021 & 0.030\\
1.00 & B & 0.020 & 0.296 & 0.010 & 0.016 & 0.004 & 0.109 & 0.297 & 0.025 & 0.004\\
\end{tabular}
\end{ruledtabular}
\end{table*}

\emph{General rank.}  A control qubit in superposition is not read.  The controlled gate acts on each basis term, and the amplitude of the term is carried along unchanged.  In this way three numbers on two qubits become three weights on six-qubit patterns and then on correlated states, without measurement or copying and without control of the loader.  The erase step removes the index register from the final state: the distinguishing bits let the data undo the register, so no record that distinguishes the components survives to spoil the interference.  For a multiplet of rank $N$ prepared from $N$ product inputs $|r_c\rangle$, the index register has $N$ used states $|m_c\rangle$ on $\lceil\log_2 N\rceil$ qubits.  The gate
\begin{equation}
 U_b|0\cdots0\rangle=\sum_{c=0}^{N-1}R_{cb}|m_c\rangle
 \label{eq:S5Ugeneral}
\end{equation}
writes column $b$ of $R$.  The fan-out uses one controlled-NOT per site at which $r_c$ differs from the base pattern, for each $c$ other than the base.  The erase step needs one distinguishing site $q_c$ per pattern,
\begin{equation}
 n_{q_c}(r_{c'})=\delta_{cc'},
 \label{eq:S5telltalegeneral}
\end{equation}
which the translations of a period-$N$ pattern provide.  The rank-2 case needs no register at all.  With two inputs the ancilla's own arm indexes the input, one column of controlled-NOT gates flips one pattern into the other on the ancilla-1 arm, and no erase step is needed.  That is the ancilla-indexed wiring of the rank-2 measurement on the $J_1$--$J_2$ chain~\cite{paper0}.

\section{S6. Single-state measurements at $L=12$ and $L=18$}

\emph{Processor and circuits.}  The single-state measurements were made on ibm\_fez, a 156-qubit processor with heavy-hexagon connectivity.  Each coupling was measured on two sets of physical qubits, A and B, chosen before the run from the calibration data of the day and shared by the seven couplings of a size.  At $L=12$ the ring sits on a native twelve-qubit loop of the processor, and each circuit has 259 native two-qubit gates.  At $L=18$ the lattice has no eighteen-qubit loop, so the periodic bond and the controlled-phase gates of the ancilla are routed by swaps, 490--510 gates per circuit.  Each circuit was executed with randomized compilation (100 random instances of gate twirling), measurement twirling, and XY4 dynamical decoupling.  The last is a repeated $X$--$Y$--$X$--$Y$ pulse sequence on idle qubits.  The shots per circuit were 60,000 at $L=12$ and 100,000 at $L=18$.  Table~\ref{tab:resources} compares the two-qubit gate counts of the executed circuits with those of the same loader under ancilla control, compiled under identical settings.

\emph{Estimators.}  For each circuit let $n_0(s)$ and $n_1(s)$ be the numbers of shots with ancilla outcome $0$ and $1$ and data-register string $s$, and $N$ the number of shots.  The estimator from all shots, fixed in advance as the primary one, is
\begin{equation}
 \langle Z_{\rm anc}\rangle=\frac1N\sum_{s}\big[n_0(s)-n_1(s)\big],
 \label{eq:S6raw}
\end{equation}
over all register strings.  The sector-selected estimator restricts the sum to the strings with $L/3$ down spins and keeps the same denominator, so that shots outside the sector contribute zero.  Dividing it by the mean fraction of in-sector shots over the circuits of the same coupling and set gives the magnitude per in-sector shot of Sec.~S5 and of Figs.~4 and 5 of the main text, a common factor that leaves every phase unchanged.  The selection is permitted because the input, each loader gate, and the twist conserve the $S^z$ of the data register.  The complex overlap $w_o$ is the value of the real-part circuit plus $i$ times that of the imaginary-part circuit, and the invariant is $\widetilde\gamma_3=\arg u_{\rm ref}(L)-\arg w_o$, read against $0$ and $\pi$, with $u_{\rm ref}(12)=e^{i\pi/6}$ and $u_{\rm ref}(18)=e^{-i5\pi/6}$ the phase factors of the odd-state overlaps of the reference multiplet, of modulus $\tfrac12$, under the bond-centered reflection of the circuits, the form derived in the main text for the single-state route.  As an example, at $L=12$, $\theta=0$, set A, the two circuits gave $\langle Z_{\rm anc}\rangle=+0.0774$ and $+0.0415$ from all shots, so $w_o=0.088\,e^{i0.157\pi}$ and $\widetilde\gamma_3=0.167\pi-0.157\pi=+0.010\pi$, the first entry of Table~\ref{tab:odd12}.  With $36.5\%$ of the shots inside the sector, the sector-selected estimator with the same denominator gives $+0.0614$ and $+0.0398$, $w_o=0.073\,e^{i0.183\pi}$, and $\widetilde\gamma_3=-0.016\pi$.  Uncertainties are one standard deviation over 1,000 multinomial bootstrap resamples of each count histogram, propagated through the estimator to the wrapped invariant.  The procedure is that of the rank-2 companion experiment~\cite{paper0}.  These intervals quantify shot noise.  The spread between the two sets of qubits exposes systematic error and is reported separately.

\emph{Results.}  Tables~\ref{tab:odd12} and \ref{tab:odd18} list every value.  At $L=12$ the invariant from all shots lies at the predicted pinned value at every coupling on both sets.  On set A it lies within $0.047\pi$ of the exact invariant of the submitted circuit, with widths of $0.014$--$0.018\pi$, and on set B within $0.040\pi$.  The two sets agree within $0.075\pi$.  The measured magnitudes $|w_o|$ are $0.071$--$0.106$ against circuit values of $0.40$--$0.42$.  At $L=18$ the invariant from all shots lies at the predicted pinned value at every coupling on both sets.  On set A it lies within $0.03\pi$ at $\theta=0$, $0.3$, $0.5$, and $1.0$.  At $\theta=0.6$, $0.7$, and $0.85$ it lies at $0.074$, $0.092$, and $0.113\pi$ from the exact value.  The widths are $0.020$--$0.027\pi$.  Set B lies within $0.11\pi$ at every coupling, with magnitudes of $0.011$--$0.018$ and widths of $0.05$--$0.10\pi$.  The two sets agree within $0.11\pi$.  The magnitudes on set A are $0.037$--$0.053$ against circuit values of $0.43$--$0.45$.  Per in-sector shot the magnitudes are $0.15$--$0.22$ at $L=12$ ($36$--$53\%$ of the circuit values) and $0.09$--$0.12$ on set A at $L=18$ ($21$--$27\%$), with $34$--$38\%$ and $17$--$22\%$ of the shots in the sector.  Sector selection changes the invariant by at most $0.034\pi$ at $L=12$ and $0.104\pi$ at $L=18$, and it brings every set-A value at $L=18$ within $0.063\pi$ of the exact invariant.  The attenuation shortens $w_o$ and leaves its phase within the deviations stated.

\emph{Why the shots outside the sector do not move the phase.}  The twist is diagonal in the computational basis, $\Utw|s\rangle=u_s|s\rangle$ with $|u_s|=1$.  For a data register in the state $\sum_sc_s|s\rangle$ on both arms, the state after the controlled twist and the closing Hadamard is
\begin{equation}
 \sum_s c_s\,\frac{(1+u_s)|0\rangle_{\rm anc}+(1-u_s)|1\rangle_{\rm anc}}{2}\,|s\rangle .
 \label{eq:S6cond}
\end{equation}
The ancilla value conditional on the register string $s$ is therefore $\operatorname{Re}u_s$, the twist phase of that string, independent of the amplitudes $c_s$.  An error that changes the data register after the controlled twist changes the string that is read and not the ancilla value attached to it, so such a shot carries the in-sector phase and lands outside the sector.  An error before the controlled twist that flips site $j$ multiplies $u_s$ by $e^{-i2\pi j/L}$ if the spin at $j$ is up and by $e^{+i2\pi j/L}$ if it is down, that is, $X_j\Utw X_j=\Utw e^{-i4\pi jS^z_j/L}$.  For errors equally likely on every site the mean of this operator over $j$ is $-(2i/L)\,\Utw\sum_j\sin(2\pi j/L)\,S^z_j$, and its expectation value vanishes in every state of the multiplet: the translation $T$ of Sec.~S3, $TS^z_jT^{-1}=S^z_{j-1}$, gives $\langle k_a|\Utw S^z_{j-1}|k_b\rangle=-e^{i(k_a-k_b-\pi/3)}\langle k_a|\Utw S^z_j|k_b\rangle$ for momenta $k_a,k_b\in\{0,\pm2\pi/3\}$, the sign coming from the wrap of the twist around the ring, $T\Utw T^{-1}=-e^{i2\pi S^z_{\rm tot}/L}\Utw$ on spin-$\tfrac12$ sites, so that three translations return the factor to one as the period of the multiplet requires, and the sum over the ring of this phase times $e^{\pm i2\pi j/L}$ is zero at every $L\ge12$.  Such shots therefore contribute a vanishing mean.  The estimator from all shots therefore has the phase of the in-sector signal and a reduced magnitude, and sector selection changes the magnitude and not the pinned value.  This is what Tables~\ref{tab:odd12} and \ref{tab:odd18} show, and the nine-entry circuits of Secs.~S5 and S7 behave alike.

\begin{table*}[t]
\caption{Single-state measurements at $L=12$ on ibm\_fez, one row per coupling.  ``Exact'' is the exact invariant of the submitted circuit.  For each set of physical qubits: the invariant from all shots, its bootstrap standard deviation $\sigma$, the sector-selected invariant, and the magnitude $|w_o|$ from all shots.  Values in units of $\pi$, read against $0$ and $1$.}
\label{tab:odd12}
\begin{ruledtabular}
\begin{tabular}{cccccccccc}
$\theta$ & exact & A, all shots & $\sigma_A$ & A, selected & $|w_o|_A$ & B, all shots & $\sigma_B$ & B, selected & $|w_o|_B$\\
\hline
0.00 & -0.003 & +0.010 & 0.015 & -0.016 & 0.088 & +0.037 & 0.013 & +0.003 & 0.099\\
0.30 & -0.001 & -0.015 & 0.014 & -0.006 & 0.089 & +0.013 & 0.012 & +0.014 & 0.104\\
0.50 & +0.003 & -0.033 & 0.016 & -0.008 & 0.080 & -0.006 & 0.013 & -0.013 & 0.097\\
0.60 & +0.003 & +0.031 & 0.014 & +0.020 & 0.094 & +0.026 & 0.014 & -0.000 & 0.096\\
0.70 & +0.988 & -0.965 & 0.017 & -0.970 & 0.073 & +0.960 & 0.014 & +0.988 & 0.087\\
0.85 & +0.997 & -0.982 & 0.018 & -0.979 & 0.071 & +0.989 & 0.012 & -0.995 & 0.104\\
1.00 & +0.989 & +0.965 & 0.016 & +0.963 & 0.080 & +0.993 & 0.012 & +0.984 & 0.106\\
\end{tabular}
\end{ruledtabular}
\end{table*}

\begin{table*}[t]
\caption{Single-state measurements at $L=18$ on ibm\_fez, as in Table~\ref{tab:odd12}.}
\label{tab:odd18}
\begin{ruledtabular}
\begin{tabular}{cccccccccc}
$\theta$ & exact & A, all shots & $\sigma_A$ & A, selected & $|w_o|_A$ & B, all shots & $\sigma_B$ & B, selected & $|w_o|_B$\\
\hline
0.00 & +0.002 & +0.010 & 0.020 & -0.003 & 0.052 & -0.071 & 0.083 & +0.033 & 0.013\\
0.30 & +0.002 & -0.022 & 0.025 & +0.000 & 0.039 & +0.014 & 0.081 & +0.037 & 0.013\\
0.50 & +0.002 & -0.016 & 0.026 & -0.002 & 0.040 & +0.043 & 0.072 & +0.011 & 0.015\\
0.60 & -0.001 & -0.075 & 0.027 & -0.011 & 0.037 & -0.024 & 0.058 & -0.009 & 0.017\\
0.70 & -1.000 & +0.908 & 0.020 & +0.946 & 0.050 & +0.892 & 0.069 & +0.973 & 0.015\\
0.85 & +0.995 & +0.882 & 0.021 & +0.933 & 0.048 & +0.986 & 0.095 & +0.976 & 0.011\\
1.00 & -0.998 & +0.973 & 0.020 & -0.987 & 0.053 & +0.996 & 0.054 & -0.944 & 0.018\\
\end{tabular}
\end{ruledtabular}
\end{table*}

\begin{table}[t]
\caption{Two-qubit gates per circuit.  ``Compiled'' is the count under identical settings for all rows (all-to-all connectivity, the basis of CZ and single-qubit gates, optimization level 3).  ``Routed'' is the count after compilation to the processor used.  The last two rows are the same loaders placed under ancilla control, the alternative that the architecture of this work avoids, compiled but not executed.}
\label{tab:resources}
\begin{ruledtabular}
\begin{tabular}{lccc}
circuit & circuits per coupling & compiled & routed\\
\hline
complete matrix, $L=6$ & 18 & 137 & 228--247\\
complete matrix, $L=12$ & 18 & 257--265 & 389--439\\
single state, $L=12$ & 2 & 248 & 259\\
single state, $L=18$ & 2 & 374 & 490--510\\
loader under ancilla control, $L=12$ (not executed) & 2 & 1,793 & --\\
loader under ancilla control, $L=18$ (not executed) & 2 & 2,673 & --\\
\end{tabular}
\end{ruledtabular}
\end{table}

\section{S7. Complete-matrix check at $L=12$}

The complete-matrix route of Sec.~S5 was executed at $L=12$ at $\theta=0.3$ and $0.85$ with the loaders of Sec.~S3, in the same run as the single-state measurements.  The entry circuits are those of the main text on fifteen qubits: the two-qubit index register $m$ next to the ancilla, the weight gates $U_a$ and the controlled $U_{ab}$ built from the columns of the eigenvector matrix $R$, the fan-out of the register onto the ring, the erase step, the shared loader, and the controlled twist.  Each of the eighteen circuits per coupling reproduces the output-basis twist matrix entry in exact arithmetic to $8\times10^{-14}$.  The circuits were executed on two sets of physical qubits, A and B.  Each circuit has 389--439 native two-qubit gates and 12,000 shots.  The sector-selected estimator requires the index register to read $00$ as well.

\begin{figure*}[htbp]
 \includegraphics[width=\textwidth]{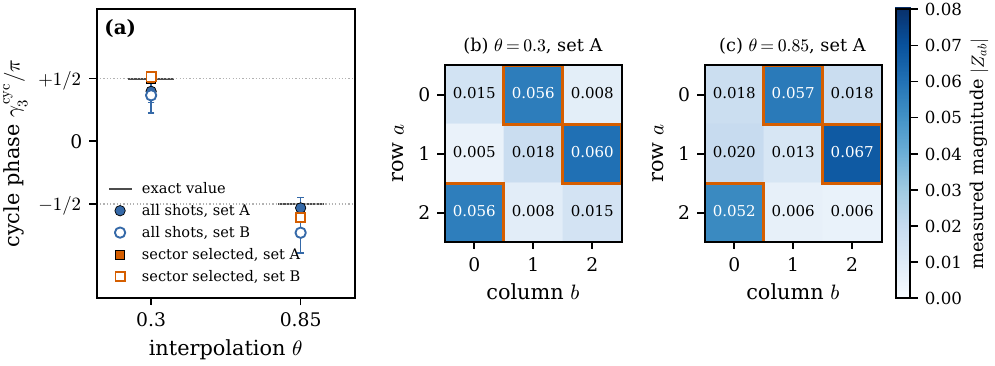}
 \caption{\textbf{Complete-matrix check at $L=12$.}  (a) Cycle phase, Eq.~\eqref{eq:cycleSM}, from all shots (circles) and with sector selection (squares) on the two sets of physical qubits (filled: set A, open: set B), against the exact value of the submitted circuits (gray bars).  Error bars: one bootstrap standard deviation of the all-shot value.  Dotted: the pinned values $\pm\pi/2$.  (b,c) Measured magnitude of each entry from all shots of set A at the two couplings.  Orange boxes mark the three cycle entries.  The six other entries are forbidden by the selection rule.}
 \label{fig:fullmatrix12}
\end{figure*}

Tables~\ref{tab:full12} and \ref{tab:full12entries} list the results and Fig.~\ref{fig:fullmatrix12} shows them.  The forbidden entries are at most $0.021$ from all shots and $0.009$ with sector selection, against cycle entries of $0.026$--$0.067$, so the selection rule is reproduced on both sets at both couplings.  The mirror entries $Z_{01}$ and $Z_{20}$, equal in magnitude by the inversion identity of the main text, agree within the sum of their bootstrap widths.  The cycle phase lies on the predicted side of zero in all four values.  The exact value is $+0.497\pi$ at $\theta=0.3$ and $-0.501\pi$ at $\theta=0.85$.  The deviations of the measured value from it are $0.100$ and $0.132\pi$ at $\theta=0.3$ and $0.030$ and $0.228\pi$ at $\theta=0.85$.  The bootstrap widths are $0.088$ and $0.140\pi$ and $0.087$ and $0.162\pi$, so each value lies within about one and a half widths of the exact value.  The widths follow from the magnitudes.  The entries of the exact momentum basis have magnitudes of $0.84$--$0.87$ on the cycle, and the processor returns $0.026$--$0.067$, between $3$ and $8\%$.  The phase of an entry of that size from 12,000 shots has a width of about $0.05\pi$, and the cycle product adds three of them.  The sector-selected cycle phases are $+0.498$ and $+0.511\pi$ at $\theta=0.3$, within $0.014\pi$ of the exact value.  At $\theta=0.85$ they are $-0.608\pi$ on both sets, $0.107\pi$ from the exact value.  The check therefore confirms on the processor the two structural facts that the single-state route relies on: the vanishing of the six forbidden entries and the pinned value.  At this depth the nine-entry circuits do not deliver the determinant phase to the precision of the single-state route.

\begin{table*}[htbp]
\caption{Complete-matrix check at $L=12$ on ibm\_fez.  For each coupling and set of physical qubits: the exact cycle phase of the submitted circuits, the cycle phase from all shots and its bootstrap standard deviation, the sector-selected cycle phase (units of $\pi$), the magnitudes of the three cycle entries $Z_{01}$, $Z_{12}$, $Z_{20}$ from all shots, and the largest magnitude among the six forbidden entries from all shots and with sector selection.}
\label{tab:full12}
\begin{ruledtabular}
\begin{tabular}{ccccccccc}
$\theta$ & set & exact & all shots & $\sigma$ & selected & cycle $|Z|$ & forbidden, all shots & forbidden, selected\\
\hline
0.3 & A & +0.497 & +0.397 & 0.088 & +0.498 & 0.056, 0.060, 0.056 & 0.018 & 0.005\\
0.3 & B & +0.497 & +0.365 & 0.140 & +0.511 & 0.037, 0.035, 0.047 & 0.021 & 0.006\\
0.85 & A & -0.501 & -0.532 & 0.087 & -0.608 & 0.057, 0.067, 0.052 & 0.020 & 0.009\\
0.85 & B & -0.501 & -0.730 & 0.162 & -0.608 & 0.042, 0.026, 0.044 & 0.016 & 0.006\\
\end{tabular}
\end{ruledtabular}
\end{table*}

\begin{table*}[htbp]
\caption{The nine measured magnitudes $|Z_{ab}|$ from all shots, for each coupling and set of Table~\ref{tab:full12}, in the row-major order $(a,b)=(0,0),(0,1),\dots,(2,2)$ of the momentum labels $k=0,2\pi/3,4\pi/3\equiv-2\pi/3$.  The cycle entries are $(0,1)$, $(1,2)$, and $(2,0)$.}
\label{tab:full12entries}
\begin{ruledtabular}
\begin{tabular}{ccccccccccc}
$\theta$ & set & $(0,0)$ & $(0,1)$ & $(0,2)$ & $(1,0)$ & $(1,1)$ & $(1,2)$ & $(2,0)$ & $(2,1)$ & $(2,2)$\\
\hline
0.3 & A & 0.015 & 0.056 & 0.008 & 0.005 & 0.018 & 0.060 & 0.056 & 0.008 & 0.015\\
0.3 & B & 0.021 & 0.037 & 0.007 & 0.005 & 0.007 & 0.035 & 0.047 & 0.005 & 0.013\\
0.85 & A & 0.018 & 0.057 & 0.018 & 0.020 & 0.013 & 0.067 & 0.052 & 0.006 & 0.006\\
0.85 & B & 0.005 & 0.042 & 0.014 & 0.015 & 0.013 & 0.026 & 0.044 & 0.016 & 0.009\\
\end{tabular}
\end{ruledtabular}
\end{table*}